\documentclass[letterpaper,journal]{IEEEtran}
\usepackage{amsmath,amsthm,amsfonts,amssymb}
\usepackage{algorithmic}
\usepackage{algorithm}
\usepackage{array}

\usepackage{textcomp}
\usepackage{url}
\usepackage{verbatim}
\usepackage{graphicx}
\usepackage{cite}

\usepackage{subcaption}
\usepackage{bm}
\usepackage{makecell}
\usepackage{diagbox}
\usepackage{multirow}
\usepackage{pifont}
\usepackage{soul,color}
\usepackage{xurl}
\usepackage{enumitem}
\usepackage{booktabs}

\allowdisplaybreaks[4]

\theoremstyle{plain}
\newtheorem{thm}{Theorem}
\newtheorem{lem}[thm]{Lemma}

\newtheorem{cor}[thm]{Corollary}
\newtheorem{prop}[thm]{Proposition}
\newtheorem{rem}{Remark}
\newtheorem{sty1}{Theorem}
\newtheorem{defi}[sty1]{Definition}
\newcommand{\E}{\mathbb E}
\newcommand{\R}{\mathbb R}
\newcommand{\C}{\mathbb C}
\newcommand{\dd}{\mathrm d}

\DeclareMathOperator{\Var}{Var}

\begin{document}
% \title{The Capacity of Inverse-Square Spiral Echoes\\ in Embodied Communication}
% \title{Geometric Capacity Limits of Embodied Communication}
\title{Capacity Limits of Embodied Communication\\ via Coherent Sensing}
\author{Runxin~Zhang,~\IEEEmembership{Member,~IEEE},
Yulin~Shao,~\IEEEmembership{Senior~Member,~IEEE}

\thanks{The authors are with the Department of Electrical and Computer Engineering, The University of Hong Kong, Hong Kong, China (e-mails: r.zhang0908@hku.hk, ylshao@hku.hk).}
}
\maketitle

\begin{abstract}
The convergence of embodied intelligence and pervasive sensing infrastructure opens up a new paradigm for information exchange: embodied communication, in which an agent encodes messages in its physical states and a receiver recovers them through sensing. 
This paper develops a geometric theory of the capacity limits of embodied communication via coherent sensing. 
Under far-field monostatic sensing, the intrinsic coupling between echo amplitude and phase gives rise to a family of inverse-square spiral (InSS) Gaussian channels. 
Although this coupling confines the scalar signal set to a one-dimensional curve, its effective geometry at the noise scale can become two-dimensional. 
We establish a joint capacity scaling law that characterizes this dimensional transition. 
Yet identical capacity pre-logs can conceal fundamentally different capacity losses due to physical coupling. 
We prove that the capacity gap to the corresponding free-phase annulus vanishes if and only if the phase winding rate grows faster than the noise-normalized echo amplitude. 
At the critical scale, we develop an entropy-based notion of effective area that determines the exact capacity gap and the unique weak limit of asymptotically capacity-achieving input distributions. 
These capacity laws extend to a broader class of spiral channels, while the geometric framework further reveals how array sensing unlocks additional information carried by physical states.
The resulting theory provides an information-theoretic foundation for jointly harnessing physical action and sensing as resources for communication.
\end{abstract}


\section{Introduction}

\subsection{Background and Motivation}

% Embodied communication is an emerging communication paradigm that enables agents to convey information through their physical states. Rather than actively transmitting information-bearing waveforms, an agent modulates information into its physical states, such as its position, posture, or configuration. The receiver, in turn, senses these states and recovers the information encoded therein. Communication is thus induced by receiver-side sensing, allowing an agent to convey information without an active wireless transmitter of its own.

\begin{figure}[!t]
    \centering
    \includegraphics[width=0.9\linewidth]{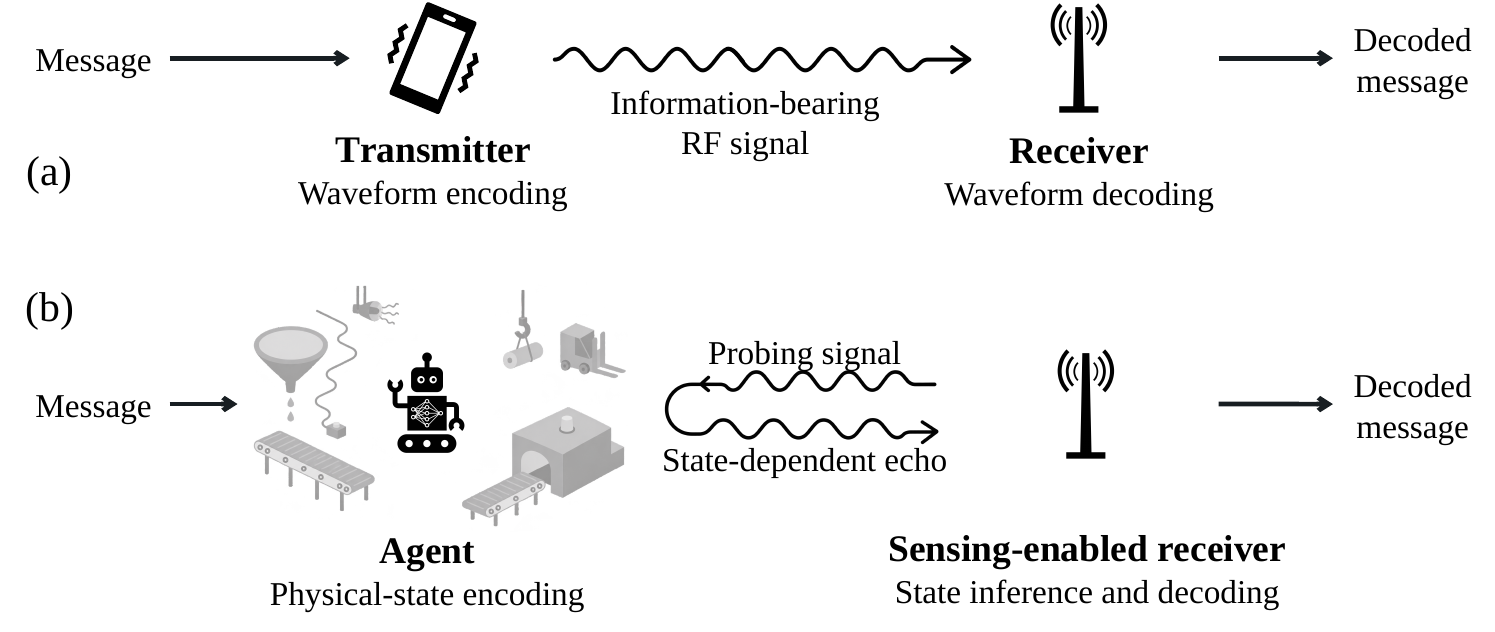}
    \caption{Conventional RF communication versus embodied communication: (a) The transmitter modulates a message onto a RF waveform, which propagates to the receiver for decoding. (b) The agent encodes a message in its physical state, without actively transmitting a message-bearing waveform of its own. Instead, pervasive sensing infrastructure enables the receiver to recover the message by sensing the agent's physical state.}
    \label{fig:embodied-communication}
\end{figure}

Embodied communication is an emerging communication paradigm that extends information exchange beyond conventional radio transmission \cite{shao2026embodied,obayashi2025embodied,grover2015information}. As artificial intelligence becomes embodied in autonomous agents, the outcomes of reasoning are increasingly manifested as physical actions in the real world \cite{duan2022survey,shao2024theory}. These actions not only alter the physical environment but also carry information about the agent's intentions that can be inferred by observers \cite{ahmadi2014information,driess2023,brohan2023,knepper2017implicit,chang2026motion}. Embodied communication exploits this inherent information-bearing property of physical actions by deliberately encoding information into an agent's physical states, such as its position, posture, or configuration, as shown in Fig.~\ref{fig:embodied-communication}. The receiver, in turn, senses these states and recovers the information encoded therein, allowing an agent to convey information without an active wireless transmitter of its own \cite{cao2026networked,lei2026nearfield,cao2026multirotor}. 

This paradigm opens up new opportunities for information exchange in scenarios where conventional wireless transmission is undesirable or impractical. Radio transmissions may be restricted in radio-quiet zones, near magnetic resonance imaging equipment, or in aircraft cabins to protect sensitive instruments from interference~\cite{zheleva2023zones,udvary2019vlc}. In such settings, an agent could convey a message through controlled movements that an external camera can detect~\cite{chang2026motion}. When space for communication circuitry is limited, microrobots can encode temperature measurements in a sequence of movements~\cite{lassiter2025microscopic}. More broadly, autonomous agents could embed information into the physical actions they already perform in accomplishing their tasks, integrating communication into their interactions with the physical world~\cite{chang2026motion,cao2026multirotor}.

From an information-theoretic perspective, embodied communication introduces a fundamentally different way of generating information-bearing signals. In the classical Gaussian channel, for example, the transmitter is free to choose its input distribution subject to an average-power constraint~\cite{cover2006}. In embodied communication, by contrast, the admissible signals are shaped directly by the physical capabilities of the agent and the underlying sensing mechanism. The physical laws governing the interaction between the agent and the sensing infrastructure therefore become intrinsic constraints on communication, giving rise to distinctive channel models and new information-theoretic questions.

In this paper, we consider a fundamental setting of embodied communication in which an agent encodes information into its physical position and a receiver recovers the information from coherent radio frequency (RF) echoes. Position is one of the most elementary controllable physical states of an embodied agent, while coherent sensing captures position-dependent variations in both the amplitude and phase of the reflected signals, as well as their spatial responses under array observations~\cite{richards2022radar,zhang2022sensing}. An intriguing channel structure emerges from the underlying propagation physics. Under far-field monostatic sensing, the common propagation response exhibits an inverse-square amplitude decay and a phase that varies linearly with the propagation range~\cite{richards2022radar}. As the range varies, this response traces an inverse-square spiral in the complex plane. Array observations further combine this common spiral response with position-dependent spatial responses. We refer to the resulting family of Gaussian channels as inverse-square spiral (InSS) Gaussian channels.

A distinctive property of the InSS channel is the intrinsic coupling between the amplitude and phase of its propagation response. At first sight, such coupling appears to impose a fundamental capacity limitation by restricting the set of admissible signals. Our central insight is that the information-bearing potential of this signal set is governed by its geometry relative to the sensing resolution. With sufficiently rapid phase winding relative to the sensing resolution, the capacity penalty imposed by amplitude-phase coupling can vanish, even though the physical coupling itself remains intact. Motivated by this insight, this paper aims to establish the fundamental capacity limits of InSS channels.

\subsection{Related Work}

This work draws on three lines of research.

\subsubsection{Embodied communication}
Physical states and actions are natural carriers of information in human communication and human-robot interaction~\cite{knepper2017implicit}.
Robots can coordinate by observing one another's actions~\cite{pagello1999cooperative,knepper2017implicit}. When several actions serve the same task, the choice among them can also convey a message~\cite{chang2026motion,cao2026multirotor}.
In wireless systems, a transmitter can encode a message by changing the propagation environment or the reflection pattern of a programmable surface. Integrated sensing and communication enables a receiver to infer the positions and velocities of objects from their echoes~\cite{zhang2022sensing,richards2022radar}.
In embodied communication, the agent selects a physical state and the receiver decodes the message from the resulting observations~\cite{shao2026embodied,chang2026motion,lassiter2025microscopic}. Examples include encoding a message in the position of a controllable scatterer or in the rotor speeds of a drone that maintains the commanded thrust and torques~\cite{lei2026nearfield,cao2026multirotor}. The reliability of decoding depends on how well the receiver can distinguish the selected states, either from a single viewpoint or by combining observations across sensing sites~\cite{shao2026embodied,lei2026nearfield,cao2026networked}.

% Embodied communication resembles backscatter communication, as information is recovered from scattered electromagnetic waves. The fundamental distinction lies in the degrees of freedom used to encode information. Backscatter communication typically relies on a dedicated tag to modulate incident RF signals, whereas embodied communication exploits the agent's inherent physical degrees of freedom, without requiring a dedicated transmitter. Moreover, since information is encoded into physical states, embodied communication extends naturally beyond the RF modality to visual, acoustic, and haptic sensing.

\subsubsection{Spiral signaling and mappings}

Spiral structures provide a means of exploiting a higher-dimensional signal space through a lower-dimensional parameterization. 
This property has been explored in modulation design and joint source-channel coding. Spiral constellations have been developed for signaling over phase-noise channels~\cite{ugolini2019spiral_tcom}.
In analog joint source-channel coding, Shannon-Kotel'nikov mappings use spirals and other nonlinear curves to map source samples to channel inputs of a different dimension~\cite{floorramstad2024}.
In these studies, spiral geometry is a design degree of freedom. In InSS channels, however, the spiral structure is prescribed 
by electromagnetic propagation. The information-theoretic question therefore shifts from designing a spiral geometry to characterizing 
the capacity supported by a physically prescribed one.

\subsubsection{Gaussian channels under input constraints}
Input constraints play a fundamental role in determining the capacity of Gaussian channels. Under average and peak power constraints, a scalar Gaussian channel admits a capacity-achieving input with finite support, while a quadrature channel admits one supported on finitely many concentric circles~\cite{smith1971,shamai1995}.
For scalar channels, the amplitude limit determines when new mass points appear and constrains the number of points in an optimal input distribution~\cite{smith1971,sharma2010transition,dytso2019mimo}. Explicit capacity bounds are available over the full amplitude range~\cite{cover2006,McKellips2004}.
For vector channels, the shape of the feasible set constrains the support of optimal inputs and affects the capacity bounds~\cite{shamai1995,dytso2019mimo,dytso2024ellipse}. Intrinsic volumes and covering numbers quantify the size of a signal set at a given resolution~\cite{Mourtada2025}. For a fixed input law, information dimension characterizes the high-SNR growth of mutual information under suitable regularity conditions~\cite{stotz2016}.

InSS channels introduce a distinctive aspect to this problem. While classical high-signal-to-noise ratio (SNR) analyses typically consider a fixed signal geometry under increasingly fine observation resolution, the signal geometry of InSS channels can itself change with the underlying propagation conditions. Their capacity is therefore governed by the interplay between an evolving signal geometry and the resolution at which it is sensed. Understanding this interplay calls for a capacity analysis beyond conventional fixed-geometry characterizations.

\subsection{Main Contributions}

The central insight of this paper is that physical constraints do not necessarily translate into fundamental limitations on communication capacity. What matters is how these constraints shape the geometry of admissible signals and how this geometry is resolved by the sensing mechanism. Building on this insight, we develop a capacity theory for InSS channels, with the following main contributions.
\begin{itemize}[leftmargin=0.5cm]
    \item We identify and formulate the InSS channel arising from embodied communication via coherent sensing, encompassing both scalar and vector observations. To characterize the capacity of channels with such intricate signaling constraints, we establish geometric capacity bounds in terms of the minimum enclosing radius, arc length, and Gaussian-weighted volume of admissible signal sets. We further establish a capacity stability bound that quantifies the impact of perturbations in the sensing map. These results provide a unified analytical foundation for the subsequent capacity analysis.
    \item For scalar InSS channels, we establish a joint capacity scaling law that characterizes the interplay between signal amplitude and phase winding. To go beyond capacity scaling, we construct an area-preserving phase correction that transforms the rapidly winding signal geometry into a tractable limiting probability structure. By developing a rigorous entropy convergence analysis, we establish the necessary and sufficient condition under which the capacity penalty imposed by amplitude-phase coupling vanishes. We further derive the exact capacity penalty under critical scaling and characterize the unique weak limit of asymptotically capacity-achieving input distributions. Remarkably, channels with identical capacity pre-logs can exhibit divergent, strictly positive, or vanishing asymptotic capacity penalties. These results are further generalized to a broader class of spiral channels.
    \item We characterize optimal signaling for scalar InSS channels under fixed propagation geometry. By exploiting the nested structure of the spiral's osculating circles and constructing a suitable enclosing ellipse, we establish exact binary optimality below an explicit sufficient amplitude threshold and identify the two optimal signaling states. At high SNR, we establish asymptotic capacity optimality of uniform signaling along the signal arc length through Fisher information analysis and matching geometric capacity bounds. These results reveal how the optimal signaling strategy adapts to the sensing resolution.
    \item For vector InSS channels, we investigate how the additional spatial information provided by array observations contributes to communication capacity. Under ideal transmit alignment, we characterize the directional contribution to capacity and establish the rapid-winding capacity limit by introducing a common-phase surface. We further establish the high-SNR capacity expansion of the limiting channel in terms of its surface area and derive performance guarantees for reusing scalar-channel codebooks in vector InSS channels.
    \item We translate the capacity theory from signal space to physical state space to establish fundamental principles for physical-state encoding. By exploiting the structure of the sensing map, we characterize optimal physical-state distributions and establish capacity equivalence across physically distinct motion domains. We further quantify the capacity loss incurred by finite position resolution through the capacity stability bound. These results reveal when additional physical degrees of freedom and finer position control translate into greater communication capacity.
\end{itemize}

\noindent\emph{Notations:}
Boldface lowercase and uppercase letters denote column vectors and matrices, respectively. $(\cdot)^\top$, $(\cdot)^*$, and $(\cdot)^H$ denote transpose, entrywise conjugation, and conjugate transpose, respectively. We use $|\cdot|$ for the scalar modulus, and $\|\cdot\|$ for the Euclidean norm. $\mathcal N$ and $\mathcal{CN}$ denote real and proper complex Gaussian distributions, respectively.  Define $[z]_+\triangleq\max\{z,0\}$ and $\log_2^+z\triangleq[\log_2z]_+$.

\begingroup
\NewCommandCopy{\modelcite}{\cite}
\renewcommand{\cite}[2][]{\modelcite{#2}}
\section{The Inverse-Square Spiral Gaussian Channel}
\label{sec:model}
We consider an embodied communication system consisting of a base station (BS) and an agent. The agent encodes information in its physical state, and the BS recovers the information from noisy observations of that state. The achievable information rate therefore depends on both the distribution of the agent's physical states and the sensing mechanism at the BS. In this section, we formulate the channel model for physical-state encoding and establish general capacity bounds in terms of the geometry of the attainable signal set.

\subsection{Channel Model}
\label{sec:channel}

\begin{figure}[!t]
\centering
\includegraphics[width=.6\linewidth]{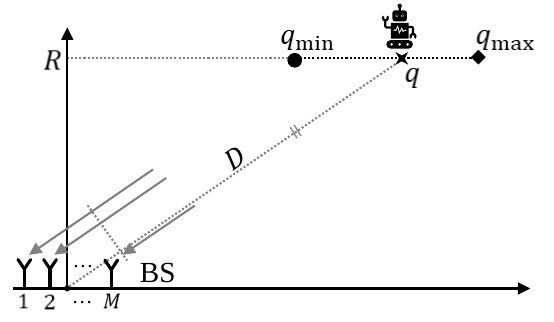}
\caption{System model of embodied communication with a mobile agent and a ULA.}
\label{fig:system}
\end{figure}

As illustrated in Fig.~\ref{fig:system}, the BS employs an $M$-element uniform linear array (ULA) for both transmission and reception. The array is centered at the origin and aligned with the $x$-axis, with an interelement spacing of $d=\lambda/2$, where $\lambda$ is the carrier wavelength. The $m$th array element is located at $(p_m,0)$, where
\begin{equation}
p_m=\left(m-\frac{M-1}{2}\right)d,
\qquad m=0,\ldots,M-1.
\label{e:positions}
\end{equation}

The agent moves along a linear track parallel to the array at a perpendicular distance $R>0$. In each channel use, the agent selects a position $(q,R)$, where $q\in\mathcal Q=[q_{\min},q_{\max}]$, and remains stationary during sensing. The distances from the agent to the array midpoint and to the $m$-th array element are $D(q)=\sqrt{R^2+q^2}$ and $D_m(q)=\sqrt{R^2+(q-p_m)^2}$, respectively.

The agent encodes information in its choice of position $q$, and the BS senses the agent through coherent backscatter. The BS transmits a common probing waveform with total transmit power $P_t$ using a unit-norm beamforming vector $\bm w\in\mathbb C^M$. The signals from the transmit elements superpose coherently at the agent and are scattered back to the BS. After matched filtering, the received signal is given by
\begin{align}
\bm y_0
&=\sqrt{P_t}
\bm h_r(q)\bm h_t^{\top}(q)
\bm w + \bm n_0 \notag\\
&\!\overset{(a)}{\approx}
\frac{\sqrt{P_t\sigma_R\alpha}}{4\pi D^2(q)}
e^{-j 2k D(q)}
\bm a(u(q))\bm a^{\top}(u(q))
\bm w + \bm n_0,
\label{e:y0}
\end{align}
where \(\bm h_t(q),\bm h_r(q)\in\mathbb C^M\) denote the forward and return channel vectors, respectively. Under free-space propagation, incorporating the agent's radar cross section \(\sigma_R\) into the forward channel and the effective receive area \(\alpha\) of each BS antenna into the return channel, their \(m\)-th entries are given by $[\bm h_t(q)]_m
=\frac{\sqrt{\sigma_R}}{\sqrt{4\pi}D_m(q)}
e^{-j\frac{2\pi}{\lambda}D_m(q)}$ and $[\bm h_r(q)]_m
=\frac{\sqrt{\alpha}}{\sqrt{4\pi}D_m(q)}
e^{-j\frac{2\pi}{\lambda}D_m(q)}$.
The additive noise \(\bm n_0\sim\mathcal{CN}(\bm 0,\sigma_n^2\bm I_M)\) is independent of the agent's position.

For far-field operation, we adopt the conventional Fraunhofer criterion $D(q)\geq 2[(M-1)d]^2/\lambda$ and assume $D(q)\gg (M-1)d$ for all $q\in\mathcal Q$. Approximation (a) then follows from the plane-wave model:
\begin{equation}
D_m(q)\approx D(q)-p_mu(q),
\qquad
D_m^{-1}(q)\approx D^{-1}(q),
\label{e:plane}
\end{equation}
where $u(q)=q/D(q)$ is the direction cosine relative to the positive array axis. Accordingly, $\bm a(u)=\left[e^{jkp_0u},e^{jkp_1u},\ldots,e^{jkp_{M-1}u}\right]^{\top}$ is the array steering vector, and $k= 2\pi/\lambda$ is the wavenumber.

Denote the minimum and maximum ranges over $\mathcal Q$ by $D_{\min}$ and $D_{\max}$, respectively. To express the channel model in normalized form, we introduce the following parameters.

\begin{defi}[Normalized channel parameters]
\label{def:normalized-parameters}~
\begin{itemize}[leftmargin=0.5cm]
    \item \emph{Normalized range:} The normalized range $x(q)$ and the range ratio $\tau$ are defined as
    \[
    x(q)\triangleq\frac{D(q)}{D_{\min}}, \qquad \tau\triangleq\frac{D_{\max}}{D_{\min}}>1,
    \]
    so that the normalized range space is $\mathcal X\triangleq x(\mathcal Q)=[1,\tau]$.

    \item \emph{Normalized echo amplitude:} The parameter
    \[
    A\triangleq\frac{\sqrt{P_t\sigma_R\alpha}}{4\pi\sigma_n D_{\min}^2}>0
    \]
    is the noise-normalized echo amplitude at the minimum range in the single-element case and determines the overall amplitude scale of the channel.

    \item \emph{Winding rate:} The parameter
    \[
    \beta\triangleq 2k D_{\min}>0
    \]
    determines the rate of propagation phase variation with respect to the normalized range.
\end{itemize}
\end{defi}

Normalizing the received signal in \eqref{e:y0} by the noise standard deviation, i.e., $\bm y\triangleq\bm y_0/\sigma_n$, yields
\begin{equation}
\bm y=A h_\beta(x(q))\bm a(u(q))\bm a^\top(u(q))\bm w+\bm n,
\label{e:ula}
\end{equation}
where $\bm n\triangleq\bm n_0/\sigma_n\sim\mathcal{CN}(\bm 0,\bm I_M)$ is the normalized noise. The range-dependent complex response $h_\beta(x(q))$ captures the common amplitude attenuation and propagation phase across the array, giving rise to the following signal geometry.

\begin{figure}[!t]
\centering
\includegraphics[width=.5\linewidth]{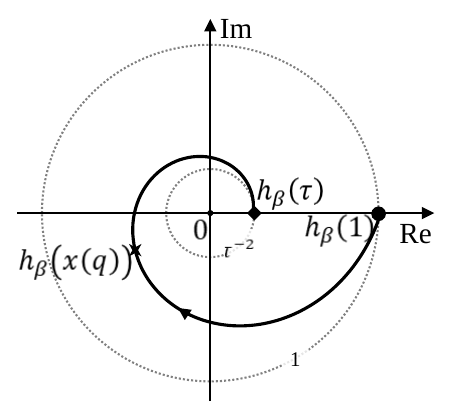}
\caption{The inverse-square spiral (InSS) $\mathcal G_\beta$ traced by the normalized range-dependent response $h_\beta(x)$, with the marked signal points corresponding to the agent positions in Fig.~\ref{fig:system}.}
\label{fig:inss}
\end{figure}

\begin{defi}[Inverse-square spiral]
\label{def:inss}
For a given range ratio $\tau>1$ and winding rate $\beta>0$, the inverse-square spiral (InSS) is defined as the signal set traced by the range-dependent complex response $h_\beta(x)$:
\[
\mathcal G_\beta\triangleq h_\beta(\mathcal X)=\left\{x^{-2}e^{-j\beta x}:x\in[1,\tau]\right\}.
\]
\end{defi}

As illustrated in Fig.~\ref{fig:inss}, the InSS characterizes the intrinsic amplitude-phase coupling induced by variations in the agent's position. As the normalized range $x$ increases from $1$ to $\tau$, the amplitude decreases according to an inverse-square law, while the unwrapped phase decreases linearly with $x$. Consequently, the signal point winds clockwise from the outer circle of radius $1$ to the inner circle of radius $\tau^{-2}$. The range ratio $\tau$ determines the radial extent of the spiral, whereas the winding rate $\beta$ governs its angular variation, with a total angular displacement of magnitude $\beta(\tau-1)$.

While the scalar InSS captures the common range-dependent response in \eqref{e:ula}, array observations additionally incorporate the direction-dependent spatial response, extending the scalar InSS geometry to the complex vector space $\mathbb C^M$. To parameterize the resulting vector signal set by the normalized range $x$, we consider a one-sided track on which the direction cosine is uniquely determined by $x$. Based on this unified signal representation, we define the InSS Gaussian channel as follows.

\begin{defi}[InSS Gaussian channel]
\label{def:inss-channel}
Let $X\triangleq x(Q)$ denote the random normalized range with distribution $F$ on $\mathcal X$. The InSS Gaussian channel is defined as
\begin{equation}
\bm y=A\bm\mu(X)+\bm n,
\label{e:channel}
\end{equation}
where $\bm\mu:\mathcal X\to\mathbb C^M$ is the continuous sensing map induced by \eqref{e:ula}, given by
\[
\bm\mu(x(q))\triangleq h_\beta(x(q))\bm a(u(q))\bm a^\top(u(q))\bm w.
\]
The associated compact signal set at unit amplitude is $\mathcal G\triangleq\bm\mu(\mathcal X)$. In particular, for $M=1$ and $w=1$, the sensing map reduces to $\mu(x)=h_\beta(x)$ and the signal set coincides with the InSS $\mathcal G_\beta$.

The capacity of the InSS Gaussian channel is defined as
\begin{equation}
\mathcal C_M(A,\beta)\triangleq\max_{F\in\mathcal P(\mathcal X)}\mathcal I_F(X;\bm y),
\label{e:C}
\end{equation}
where $\mathcal P(\mathcal X)$ denotes the set of all probability measures on $\mathcal X$, and $\mathcal I_F(X;\bm y)$ denotes the mutual information induced by $F$.
\end{defi}
For a compact signal set $\mathcal G\subseteq\mathbb C^M$, denote its Gaussian channel capacity at amplitude $A$ by $C_M(\mathcal G)$, so that $C_M(\mathcal G)=\mathcal C_M(A,\beta)$ for the InSS Gaussian channel.

A distinctive feature of embodied communication is that the physical state itself serves as the information-bearing input. In the channel model above, variations in the agent's position jointly affect the amplitude, propagation phase, and spatial response of the received signal, constraining the attainable signals to the set $A\mathcal G$. Consequently, the capacity scaling depends not only on the physical degrees of freedom but also on the geometry of the induced signal set at the noise scale. As will be shown in Section~\ref{sec:scalar}, a one-dimensional range input can attain the same high-SNR capacity pre-log as a two-dimensional signal region under suitable joint scaling of the amplitude and winding rate. This motivates the geometric capacity analysis in the following subsection.

\subsection{Geometric Capacity Bounds}
\label{sec:geometry}
The achievable information rate depends on how well the points in the signal set can be distinguished in noise. Intuitively, a larger signal set can accommodate more distinguishable signals, and increasing the amplitude $A$ enlarges the pairwise signal distances relative to the noise level. Theorem~\ref{thm:geom} formalizes this intuition by establishing geometric capacity bounds for compact signal sets in $\mathbb C^M$. To provide an intuitive visualization of these bounds, Fig.~\ref{fig:geometry} illustrates the scalar case $M=1$, where the enclosing-ball, arc-length, and volume geometries can be visualized directly in the complex plane.

\begin{figure}[!t]
    \centering
    \begin{subfigure}[t]{.32\linewidth}
        \centering
        \begin{minipage}[c][.95\linewidth][c]{\linewidth}
            \centering
            \includegraphics[width=.3\linewidth]{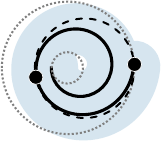}
        \end{minipage}
        \caption{Enclosing ball}
        \label{fig:geom-ball}
    \end{subfigure}\hfill
    \begin{subfigure}[t]{.32\linewidth}
        \centering
        \begin{minipage}[c][.95\linewidth][c]{\linewidth}
            \centering
            \includegraphics[width=.9\linewidth]{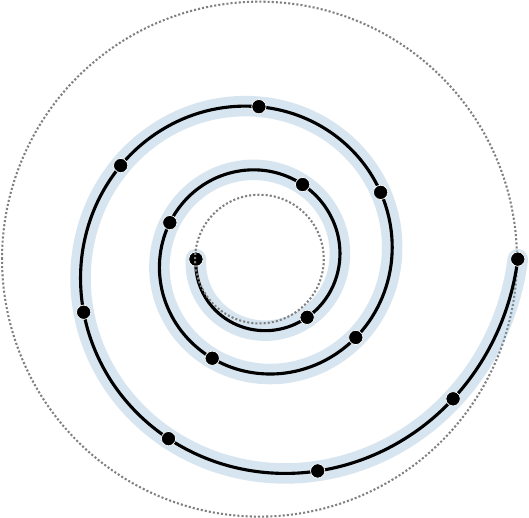}
        \end{minipage}
        \caption{Arc length}
        \label{fig:geom-arc}
    \end{subfigure}\hfill
    \begin{subfigure}[t]{.32\linewidth}
        \centering
        \begin{minipage}[c][.95\linewidth][c]{\linewidth}
            \centering
            \includegraphics[width=.9\linewidth]{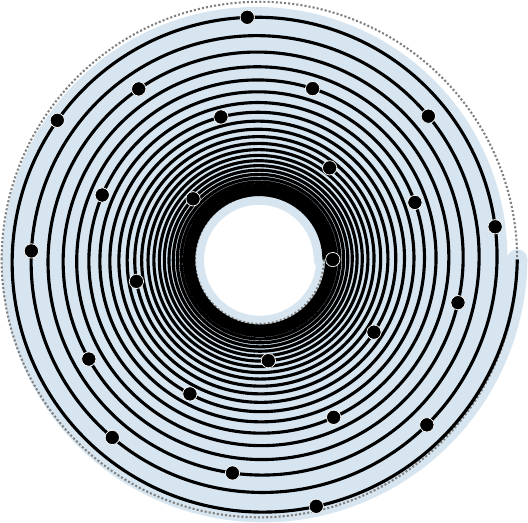}
        \end{minipage}
        \caption{ Volume  }
        \label{fig:geom-volume}
    \end{subfigure}
    \caption{Geometric interpretations of the capacity bounds in Theorem~\ref{thm:geom}, illustrated for $M=1$: (a) enclosing circle at low SNR, (b) resolvable spiral at high SNR, and (c) effective annulus under fast winding.}
    \label{fig:geometry}
\end{figure}

\begin{thm}[Geometric capacity bounds]
\label{thm:geom}
For any nonempty compact signal set $\mathcal G\subseteq\C^M$ and amplitude $A\geq 0$, the channel capacity satisfies
\begin{equation}
C_M(\mathcal G)\leq U_M (\mathcal G) = 
\min\left\{
U_M^{\rm (b)}(\mathcal G),
U_M^{\rm (a)}(\mathcal G),
U_M^{\rm (v)}(\mathcal G)
\right\},
\label{e:geom}
\end{equation}
where the three bounds are defined as follows.
\begin{itemize}[leftmargin=0.5cm]
    \item \emph{Minimum enclosing ball bound:} Denoting the radius of the minimum enclosing ball of $\mathcal G$ by $r_{\mathcal G}$, we have
\begin{equation}
U_M^{\rm (b)}(\mathcal G)
\triangleq M\log_2\!\left(1+\frac{A^2r_{\mathcal G}^2}{M}\right).
\label{e:ball}
\end{equation}
    \item \emph{Arc length bound:} For a rectifiable path with image $\mathcal G$, let $L_M$ denote its arc length at unit amplitude ($L_1$ in the scalar case). Then
\begin{equation}
U_M^{\rm (a)}(\mathcal G)
\triangleq \log_2\!\left(1+\frac{A L_M }{\sqrt{\pi e}}\right).
\label{e:arc}
\end{equation}
    \item \emph{Volume bound:} For $s>0$, define the Gaussian-weighted volume associated with the scaled signal set $A\mathcal G$ as $Z_s(\mathcal G)\triangleq
\int_{\C^M}
\exp\!\left(-s\min_{{\bm g}\in\mathcal G}
\|{\bm y}-A{\bm g}\|^2\right)\dd{\bm y}$.
The corresponding bound is
\begin{equation}
U_M^{\rm (v)}(\mathcal G)
\triangleq \inf_{s>0}\left\{
\log_2\!\frac{Z_s(\mathcal G)}{(\pi e)^M}
+\frac{sM}{\ln 2}\right\}.
\label{e:volume}
\end{equation}
\end{itemize}
\end{thm}

\begin{proof}
For the minimum enclosing ball bound, denoting the center of the ball by ${\bm c}_{\mathcal G}$, we have
\begin{equation}
\E\|\bm\mu(X)-\E[\bm\mu(X)]\|^2
\leq \E\|\bm\mu(X)-{\bm c}_{\mathcal G}\|^2
\leq r_{\mathcal G}^2.
\label{e:variance}
\end{equation}
The Gaussian maximum-entropy principle and the arithmetic-geometric mean inequality then yield \eqref{e:ball}.

For the arc length bound, an arc-length parametrization gives a $1$-Lipschitz map from $[0, L_M ]$ onto $\mathcal G$. Every input law on $\mathcal G$ admits a lift to this interval. After embedding the interval in $\R^{2M}$, we extend the map by first projecting orthogonally onto the interval. The extension is nonexpansive, so the capacity cannot exceed that of a real Gaussian channel with noise variance $1/2$ and inputs in $[-A L_M /2,A L_M /2]$~\cite{AishwaryaLi2025}. The peak-amplitude constraint on this channel yields \eqref{e:arc}~\cite{McKellips2004}.

For the volume bound, we choose an auxiliary output density proportional to $\exp(-s\min_{{\bm g}\in\mathcal G}\|{\bm y}-A{\bm g}\|^2)$. Its normalizing constant $Z_s(\mathcal G)$ measures the effective volume of a soft neighborhood of $A\mathcal G$, with a characteristic width of $s^{-1/2}$. The expected divergence from the conditional output law to this density bounds the mutual information from above~\cite{LapidothMoser2003}. Thus,
\begin{align}
\mathcal I(X;\bm y)
&\leq \log_2\!\frac{Z_s(\mathcal G)}{(\pi e)^M}
+\frac{s}{\ln 2}\E\min_{{\bm g}\in\mathcal G}\|\bm y-A{\bm g}\|^2\notag\\
&\!\overset{(a)}{\leq} \log_2\!\frac{Z_s(\mathcal G)}{(\pi e)^M}
+\frac{sM}{\ln 2},
\label{e:duality}
\end{align}
where (a) follows from $\min_{{\bm g}\in\mathcal G}\|\bm y-A{\bm g}\|^2
\leq \|\bm n\|^2$ and $\E\|\bm n\|^2=M$. Maximizing over the input distribution and taking the infimum over $s>0$ yield \eqref{e:volume}.
\end{proof}

The preceding bounds characterize capacity in terms of the geometry of a given signal set. To compare channels with different signal geometries, we further establish a stability bound that relates the variation in mutual information and capacity to perturbations of the sensing map.

\begin{lem}[Capacity stability under sensing perturbations]
\label{lem:stability}
Consider two channels of the form \eqref{e:channel} with a common amplitude $A$ and sensing maps $\bm\mu_0$ and $\bm\mu_1$ defined on the same input space $\mathcal X$. Denote the corresponding signal sets and channel outputs by $\mathcal G_i$ and $\bm y_i$, respectively, for $i=0,1$, and the minimum enclosing radius of $\mathcal G_0\cup\mathcal G_1$ by $r$. For any input distribution $F\in\mathcal P(\mathcal X)$,
\begin{equation}
\left|\mathcal I_F(X;\bm y_1)-\mathcal I_F(X;\bm y_0)\right|
\leq \frac{2A\varepsilon_F}{\ln 2}\min\{Ar,\sqrt M\},
\label{e:rate-stab}
\end{equation}
where $\varepsilon_F\triangleq \sqrt{\E_F\|\bm\mu_1(X)-\bm\mu_0(X)\|^2}$. Consequently,
\begin{equation}
\left|C_M(\mathcal G_1)-C_M(\mathcal G_0)\right|
\leq \frac{2A\varepsilon_{\max}}{\ln 2}\min\{Ar,\sqrt M\},
\label{e:cap-stab}
\end{equation}
where $\varepsilon_{\max}\triangleq\sup_{x\in\mathcal X}\|\bm\mu_1(x)-\bm\mu_0(x)\|$.
\end{lem}

\begin{proof}
For a fixed input distribution $F$, consider the interpolating sensing map $\bm\mu_t=(1-t)\bm\mu_0+t\bm\mu_1$ for $t\in[0,1]$, with the corresponding channel output $\bm y_t=A\bm\mu_t+\bm n$. For $A>0$, we have
\begin{align}
&\hspace{-0.5cm}\left|\mathcal I_F(X;\bm y_1)-\mathcal I_F(X;\bm y_0)\right|\notag\\
&\!\overset{(a)}{\leq}
\frac{2A^2}{\ln 2}\int_0^1
\Big|\E_F\big[
(\bm\mu_1-\bm\mu_0)^H 
(\bm\mu_t-\E_F[\bm\mu_t\mid\bm y_t])
\big]\Big|\dd t\notag\\
&\!\overset{(b)}{\leq}
\frac{2A^2 }{\ln 2} \cdot \varepsilon_F \cdot
\int_0^1
\sqrt{\E_F\|\bm\mu_t-\E_F[\bm\mu_t\mid\bm y_t]\|^2}
\,\dd t\notag\\
&\!\overset{(c)}{\leq}
\frac{2A^2\varepsilon_F}{\ln 2}
\min\{r,\sqrt M/A\}\notag\\
&=\frac{2A\varepsilon_F}{\ln 2}\min\{Ar,\sqrt M\},
\label{e:interpolation}
\end{align}
where (a) follows from the gradient of mutual information and the triangle inequality~\cite{PalomarVerdu2006}. Step (b) follows from the Cauchy--Schwarz inequality. For (c), the conditional mean minimizes the mean-square error in estimating $\bm\mu_t$. Comparing it with the center of the minimum enclosing ball of $\mathcal G_0\cup\mathcal G_1$ and with $\bm y_t/A$ gives the two bounds. This establishes \eqref{e:rate-stab}. Since $\varepsilon_F\leq\varepsilon_{\max}$ for all $F$, taking the supremum over the input distributions yields \eqref{e:cap-stab}.
\end{proof}

\endgroup
\section{Capacity of Scalar InSS Channels}
\label{sec:scalar}

We begin with the single-element case $M=1$, for which the coherent echo depends solely on the range between the agent and the BS. Setting $w=1$ without loss of generality, \eqref{e:ula} reduces to the scalar InSS channel $y_\beta=Ah_\beta(X)+n$.
Then, to quantify the contribution of phase variations and the capacity penalty imposed by amplitude-phase coupling, we compare the InSS channel with two benchmark channels. All three channels share the same range of noiseless amplitudes $[A/\tau^2,A]$:
\begin{itemize}[leftmargin=0.5cm]
    \item \emph{Amplitude-only channel:} The signal set is $\mathcal G_0=\{x^{-2}:x\in[1,\tau]\}$, with capacity $\mathcal C_1(A,0)$.
    \item \emph{Scalar InSS Channel:} The signal set is $\mathcal G_\beta=\{x^{-2}e^{-j\beta x}:x\in[1,\tau]\}$, with capacity $\mathcal C_1(A,\beta)$.
    \item \emph{Free-phase channel:} The signal set is $\mathcal G_\infty=\{g\in\C:\tau^{-2}\leq |g|\leq 1\}$, with capacity $\mathcal C_1(A,\infty)$.
\end{itemize}
Using the amplitude-only and free-phase channels as references, we define the \emph{phase gain} and \emph{coupling loss}, respectively, as
\begin{align}
\Delta_{\rm ph}(A,\beta)
&\triangleq \mathcal C_1(A,\beta)-\mathcal C_1(A,0),
\label{e:gap1}\\
\Delta_{\rm cp}(A,\beta)
&\triangleq \mathcal C_1(A,\infty)-\mathcal C_1(A,\beta).
\label{e:gap2}
\end{align}

\subsection{Joint Capacity Scaling}
\label{sec:benchmarks}

Building on the high-SNR capacity growth laws of the amplitude-only and free-phase channels, we seek to characterize how the capacity of the InSS channel scales relative to these two benchmarks under joint variations in the normalized amplitude $A$ and winding rate $\beta$. The following theorem establishes this joint scaling law.

\begin{thm}[Joint capacity growth]
\label{thm:growth}
Fix $\tau>1$ and allow $\beta\geq0$ to vary with $A$. The three capacities satisfy
\begin{equation}
 \mathcal C_1(A,0)\leq\mathcal C_1(A,\beta)\leq\mathcal C_1(A,\infty).
 \label{e:order}
\end{equation}
As $A\to\infty$,
\begin{align}
 \mathcal C_1(A,0)&=\log_2\!\frac{A(1-\tau^{-2})}{\sqrt{\pi e}}+O_\tau(A^{-1}),\label{e:real-growth}\\
 \mathcal C_1(A,\beta)&=\log_2 A+\log_2\min\{1+\beta,A\}+O_\tau(1),\label{e:spiral-growth}\\
 \mathcal C_1(A,\infty)&=\log_2\!\frac{A^2(1-\tau^{-4})}{e}+o(1).\label{e:annulus-growth}
\end{align}
Consequently, the phase gain and coupling loss satisfy
\begin{align}
 \Delta_{\rm ph}(A,\beta)&=\log_2\min\{1+\beta,A\}+O_\tau(1),\label{e:phase-gain}\\
 \Delta_{\rm cp}(A,\beta)&=\log_2^+\!\frac{A}{1+\beta}+O_\tau(1).\label{e:coupling-loss}
\end{align}
All $O_\tau(1)$ terms are uniformly bounded over $A\geq2$ and $\beta\geq0$ by constants depending only on $\tau$.
\end{thm}

\begin{proof}
The modulus map sends $\mathcal G_\beta$ onto $\mathcal G_0$ and contracts pairwise distances. Such a contraction cannot increase output entropy under isotropic Gaussian noise, so $\mathcal I_F(X;y_0)\leq\mathcal I_F(X;y_\beta)$ for every input distribution $F$. Maximizing over $F$ gives the first inequality in \eqref{e:order}, while the inclusion $\mathcal G_\beta\subseteq\mathcal G_\infty$ gives the second.

\emph{Benchmark capacities:} The amplitude-only channel is equivalent to a real Gaussian channel with an input interval of length $ A L_1 $ and noise variance $1/2$. Here $L_1=1-\tau^{-2}$ because $\beta=0$. A uniform input gives a lower bound by the entropy power inequality. The peak-amplitude constraint gives an upper bound with the same high-SNR asymptote. Together, these bounds give
\[
\tfrac12\log_2\!\left(1+\frac{ A^2 L_1^2}{\pi e}\right)
\leq \mathcal C_1(A,0)
\leq \log_2\!\left(1+\frac{ A L_1}{\sqrt{\pi e}}\right),
\]
which establishes \eqref{e:real-growth}.

For the free-phase channel, the high-SNR capacity of a bounded signal region is given by the logarithm of its area minus the noise entropy, up to $o(1)$ \cite{koch2012dense}. Applying this result to the annulus $A\mathcal G_\infty$, of area $\pi A^2(1-\tau^{-4})$, yields \eqref{e:annulus-growth}.

\emph{Upper bound on $\mathcal C_1(A,\beta)$:} The unit-amplitude arc length of $\mathcal G_\beta$ satisfies
\[
 L_1 =\int_1^\tau |h_\beta'(x)|\dd x
\leq(\tau-1)(2+\beta),
\]
and its minimum enclosing radius is at most one. Applying the geometric capacity bounds in \eqref{e:ball} and \eqref{e:arc}, we obtain
\begin{align*}
\mathcal C_1(A,\beta)
&\leq\min\left\{
\log_2(1+A^2),
\log_2\!\left(1+\frac{A L_1 }{\sqrt{\pi e}}\right)
\right\}\\
&\leq\log_2 A+\log_2\min\{1+\beta,A\}+O_\tau(1),
\end{align*}
where the remainder is uniform over $A\geq2$ and $\beta\geq0$.

\emph{Lower bound on $\mathcal C_1(A,\beta)$:} For $A\geq2$, we consider two codebook constructions on $A\mathcal G_\beta$.

The first codebook samples the spiral at unit radial increments starting from $A\tau^{-2}$. It has a minimum separation of at least one and cardinality $K_r=1+\lfloor A(1-\tau^{-2})\rfloor\geq A(1-\tau^{-2})$.

The second codebook exploits both radial and angular separation. For $\beta(\tau-1)\geq4\pi$, the spiral has $J=\lfloor\beta(\tau-1)/(2\pi)\rfloor$ complete turns. Selecting every $s$th turn with $s=\lceil\beta/A\rceil$ and sampling $m_\phi=\lfloor A\rfloor$ equally spaced angles per selected turn gives $x_{k,l}=1+(2\pi/\beta)(k+l/m_\phi)$, where $k=0,s,2s,\ldots$ with $k<J$ and $l=0,\ldots,m_\phi-1$. Signals at distinct angles are separated by at least $2A\tau^{-2}\sin(\pi/m_\phi)\geq4\tau^{-2}$, while those at the same angle on different selected turns are separated by at least $4\pi As/(\beta\tau^3)\geq4\pi/\tau^3$, since $|(x^{-2})'|\geq2/\tau^3$. The codebook cardinality satisfies
\begin{align*}
K_\phi
&=m_\phi\lceil J/s\rceil
\geq\frac{m_\phi J}{s}\\
&\!\overset{(a)}{\geq}
\frac{A\beta(\tau-1)}{8\pi(1+\beta/A)}
\overset{(b)}{\geq}
\frac{A(\tau-1)}{16\pi}\min\{\beta,A\},
\end{align*}
where (a) follows from $m_\phi\geq A/2$, $J\geq\beta(\tau-1)/(4\pi)$, and $s\leq1+\beta/A$, and (b) follows from $\beta/(1+\beta/A)\geq\frac12\min\{\beta,A\}$. For $\beta(\tau-1)<4\pi$, we set $K_\phi=0$.

Choosing the larger of the two codebooks gives $K=\max\{K_r,K_\phi\}$ signals with minimum distance at least $\delta=\min\{1,4/\tau^2,4\pi/\tau^3\}$. The preceding cardinality bounds imply
\begin{align*}
\log_2 K
&=\log_2\max\{K_r,K_\phi\}\\
&\geq\log_2 A+\log_2\max\{1,\min\{\beta,A\}\}-O_\tau(1)\\
&\geq\log_2 A+\log_2\min\{1+\beta,A\}-O_\tau(1).
\end{align*}

Denote the resulting codewords by $\{z_i\}_{i=1}^K$, with $z_i=Ah_\beta(x_i)$, and define $d_{ij}=z_i-z_j$. Assigning equal probability to the corresponding range samples $\{x_i\}_{i=1}^K$ yields
\begin{align*}
\mathcal C_1&(A,\beta)
\geq\mathcal I(X;y_\beta)\\
&=\log_2 K-\frac{1}{K}\sum_{i=1}^K
\E\log_2\sum_{j=1}^K
e^{-|d_{ij}|^2-2\Re(n^*d_{ij})}\\
&\!\overset{(a)}{\geq}\log_2 K-2\log_2 e
-\log_2\max_i\sum_{j=1}^K e^{-|d_{ij}|^2/2}\\
&\!\overset{(b)}{\geq}\log_2 K-2\log_2 e
-\log_2\sum_{k=0}^\infty(2k+3)^2e^{-k^2\delta^2/2}\\
&\geq\log_2 A+\log_2\min\{1+\beta,A\}-O_\tau(1),
\end{align*}
where (a) follows from $-2\Re(n^*d_{ij})\leq2|n|^2+|d_{ij}|^2/2$ and $\E|n|^2=1$, and (b) follows by packing disjoint disks of radius $\delta/2$ centered at the codewords satisfying $k\delta\leq|d_{ij}|<(k+1)\delta$ within a disk of radius $(k+3/2)\delta$ centered at $z_i$. Thus, there are at most $(2k+3)^2$ codewords. Since $\delta>0$ depends only on $\tau$, the series is bounded by a constant independent of $A$ and $\beta$. Combining the upper and lower bounds establishes \eqref{e:spiral-growth}.

Finally, substituting \eqref{e:real-growth}-\eqref{e:annulus-growth} into \eqref{e:gap1} and \eqref{e:gap2} yields \eqref{e:phase-gain} and \eqref{e:coupling-loss}.
\end{proof}

Theorem~\ref{thm:growth} reveals how the amplitude $A$ and winding rate $\beta$ jointly determine the number of distinguishable echoes. Increasing $A$ expands the signal set, whereas increasing $\beta$ adds more turns within the same radial interval. For fixed $\tau$, the radial spacing between successive turns is of order $A/\beta$. Accordingly, the phase gain grows logarithmically with $1+\beta$ and saturates at $\log_2 A+O_\tau(1)$, as characterized by \eqref{e:phase-gain}. The following proposition further quantifies the phase gain at a given amplitude and establishes conditions under which faster winding increases capacity.

\begin{prop}[Phase gain bound]
\label{prop:phase}
For any $0\leq\beta_1 \leq \beta_2 \leq \pi / (\tau-1)$, we have
\begin{equation}
\mathcal I_F(X;y_{\beta_1})\leq\mathcal I_F(X;y_{\beta_2}),\quad
\mathcal C_1(A,\beta_1)\leq\mathcal C_1(A,\beta_2)
\label{e:halfturn}
\end{equation}
for every input distribution $F\in\mathcal P(\mathcal X)$. Furthermore, for any $\beta\geq0$,
\begin{equation}
0\leq\Delta_{\rm ph}(A,\beta)
\leq\frac{A^2\beta^2(1-\tau^{-1})^2}{4\ln 2}.
\label{e:gain-bounds}
\end{equation}
\end{prop}

\begin{proof}
For a fixed input distribution $F$ and arbitrary $\beta_1,\beta_2\geq0$, consider the interpolating observation
\[
\bm y_t=
\begin{bmatrix}
A\sqrt{1-t}\,h_{\beta_1}(X)+n_1\\
A\sqrt{t}\,h_{\beta_2}(X)+n_2
\end{bmatrix},
\quad t\in[0,1],
\]
where $n_1,n_2\sim\mathcal{CN}(0,1)$ are independent of each other and of $X$. Conditional on $\bm y_t$, draw $X_1$ and $X_2$ independently from the posterior distribution of $X$. We have
\begin{align}
\label{e:phase-mmse}
&\mathcal I_F(X;y_{\beta_2})-\mathcal I_F(X;y_{\beta_1})\\
&\!\overset{(a)}{=}\frac{A^2}{\ln 2}\int_0^1
\E_F\big[\Var(h_{\beta_2}(X)\mid\bm y_t)
-\Var(h_{\beta_1}(X)\mid\bm y_t)\big]\dd t
\notag\\
&\!\overset{(b)}{=}\frac{A^2}{2\ln 2}\int_0^1
\E_F\big[|h_{\beta_2}(X_1)-h_{\beta_2}(X_2)|^2
\notag\\
&\hspace{3.2cm}-|h_{\beta_1}(X_1)-h_{\beta_1}(X_2)|^2\big]\dd t
\notag\\
&=\frac{A^2}{\ln 2}\int_0^1 \!\! \E_F \!\! \left[
\frac{\cos(\beta_1(X_1-X_2))-\cos(\beta_2(X_1-X_2))}
{(X_1X_2)^2}
\right]\dd t,\notag
\end{align}
where (a) follows from the complex I--MMSE identity~\cite{guo2005}. Step (b) expresses the conditional variance in terms of two independent posterior draws. For $0\leq\beta_1\leq\beta_2\leq\pi/(\tau-1)$, we have $0\leq\beta_1|X_1-X_2|\leq\beta_2|X_1-X_2|\leq\pi$. Thus, the integrand in \eqref{e:phase-mmse} is nonnegative, establishing the mutual information inequality in \eqref{e:halfturn}. Maximizing over $F$ gives the corresponding capacity inequality.

Setting $\beta_1=0$ and $\beta_2=\beta$ in \eqref{e:phase-mmse}, we obtain
\begin{align*}
\mathcal I_F&(X;y_\beta)-\mathcal I_F(X;y_0)\\
&\!\overset{(a)}{\leq}
\frac{A^2\beta^2}{2\ln 2}\int_0^1
\E_F[(X_1^{-1}-X_2^{-1})^2]\dd t\\
&=\frac{A^2\beta^2}{\ln 2}\int_0^1
\E_F[\Var(X^{-1}\mid\bm y_t)]\dd t\\
&\!\overset{(b)}{\leq}
\frac{A^2\beta^2(1-\tau^{-1})^2}{4\ln 2},
\end{align*}
where (a) follows from $1-\cos v\leq v^2/2$, and (b) follows from the variance bound for $X^{-1}\in[\tau^{-1},1]$. Consequently,
\begin{align*}
0\leq\Delta_{\rm ph}(A,\beta)
&\leq\sup_{F\in\mathcal P(\mathcal X)}
\big\{\mathcal I_F(X;y_\beta)-\mathcal I_F(X;y_0)\big\}\\
&\leq\frac{A^2\beta^2(1-\tau^{-1})^2}{4\ln 2},
\end{align*}
where the first inequality follows from \eqref{e:order}. This establishes \eqref{e:gain-bounds}.
\end{proof}

Proposition~\ref{prop:phase} shows how increasing the winding rate can enhance capacity by improving the distinguishability of coherent echoes. A natural question is how rapidly $\beta$ must grow with $A$ for the capacity of the coherent state-encoding channel to approach that of the free-phase channel. This motivates the analysis of the coupling loss in the next subsection.

\subsection{Critical-Scale Capacity}
\label{sec:critical}

To assess how closely the coherent state-encoding channel can approach the free-phase benchmark, we characterize the coupling loss in terms of the growth rate of $\beta$ relative to $A$, identifying three distinct regimes in which the loss diverges, converges to a positive constant, or vanishes. Of particular interest is the critical regime $\beta/A\to c\in(0,\infty)$, where the two channels share the same capacity pre-log, yet the exact capacity offset and the asymptotically optimal input distribution require further characterization.

At finite $A$, the volume bound of Theorem~\ref{thm:geom} gives $\mathcal C_1(A,\infty)\le U_1^{\rm (v)}(\mathcal G_\infty)$ for the free annulus and $\mathcal C_1(A,\beta)\le U_1^{\rm (v)}(\mathcal G_\beta)$ for the spiral. To bound the coupling loss itself, we match each annular echo to a point on the spiral.

\begin{lem}[Coupling loss bound]
\label{lem:winding}
For $\beta(\tau-1)\geq2\pi$,
\begin{equation}
0\leq\Delta_{\rm cp}(A,\beta)
\leq\frac{8\pi\min\{A^2,A\}}{\beta\ln 2}.
\label{e:winding-gap}
\end{equation}
Consequently, $\mathcal C_1(A,\beta)\to\mathcal C_1(A,\infty)$ as $\beta\to\infty$.
\end{lem}

\begin{proof}
For each $g=x^{-2}e^{j\phi}\in\mathcal G_\infty$, choose $x'\in\mathcal X$ closest to $x$ among the solutions to $-\beta x'\equiv\phi\pmod{2\pi}$. The corresponding signal $g'=h_\beta(x')\in\mathcal G_\beta$ has the same phase as $g$. Then denote by $G$ a random signal drawn from the capacity-achieving distribution on $\mathcal G_\infty$ and by $G'$ its image under this mapping. By \eqref{e:order} and the feasibility of $G'$ on $\mathcal G_\beta$, we have
\begin{align}
0\leq\Delta_{\rm cp}&(A,\beta)\leq\mathcal I(G;AG+n)-\mathcal I(G';AG'+n)\notag\\
&\!\overset{(a)}{=}
\mathcal I(G;AG+n)-\mathcal I(G;AG'+n)\notag\\
&\!\overset{(b)}{\leq}
\frac{2A\min\{A,1\}}{\ln 2}
\sup_{g\in\mathcal G_\infty}|g'-g|\notag\\
&=\frac{2A\min\{A,1\}}{\ln 2}
\sup_{g\in\mathcal G_\infty}|x'^{-2}-x^{-2}|\notag\\
&\!\overset{(c)}{\leq}
\frac{4A\min\{A,1\}}{\ln 2}
\sup_{g\in\mathcal G_\infty}|x'-x|\notag\\
&\!\overset{(d)}{\leq}
\frac{8\pi\min\{A^2,A\}}{\beta\ln 2},
\label{e:curvegap}
\end{align}
where (a) follows because $G'$ is a deterministic function of $G$, (b) follows from \eqref{e:rate-stab} with $G$ as the common input and both signal sets contained in the unit disk, and (c) follows from the mean value theorem with $|(x^{-2})'|\leq2$ on $\mathcal X$. Finally, (d) follows because consecutive phase-matching solutions are spaced by $2\pi/\beta$ and $\beta(\tau-1)\geq2\pi$, ensuring $|x'-x|\leq2\pi/\beta$ for every $g\in\mathcal G_\infty$.
\end{proof}

Lemma~\ref{lem:winding} bounds the coupling loss in terms of the radial displacement required to match the phase of a signal in the free-phase channel. As $\beta/A\to\infty$, this displacement becomes negligible relative to the noise level.
The following theorem further establishes the necessity of this scaling condition and further characterizes the exact capacity offset and the asymptotically optimal input distribution in the critical regime.

\begin{thm}[Critical-scale capacity]
\label{thm:critical}
As $A\to\infty$ with $\tau$ fixed and $\beta\geq0$ allowed to vary with $A$, the coupling loss satisfies
\begin{align}
\beta/A&\to0
&\Longleftrightarrow&\quad \Delta_{\rm cp}(A,\beta)\to\infty,
\label{e:lossregime1}\\
\beta/A&\to c\in(0,\infty)
&\Longleftrightarrow&\quad \Delta_{\rm cp}(A,\beta)\to g_\tau(c),
\label{e:lossregime2}\\
\beta/A&\to\infty
&\Longleftrightarrow&\quad \Delta_{\rm cp}(A,\beta)\to0,
\label{e:lossregime3}
\end{align}
where the limiting coupling loss in the critical regime is
\begin{equation}
g_\tau(c)=\log_2\frac{\pi(1-\tau^{-4})}{Z_c}>0,
\label{e:criticalloss}
\end{equation}
with $Z_c\triangleq 2\int_1^\tau x^{-5}e^{\mathcal{H}_c(x)}\,\dd x$, and $\mathcal{H}_c(x)$ denoting the circular differential entropy in nats of $\mathcal N(0,c^2x^6/8)$ wrapped onto $[-\pi,\pi)$.

In the critical regime $\beta/A\to c\in(0,\infty)$, the following input density achieves capacity up to $o(1)$ bits per channel use:
\begin{equation}
f_{X,c}(x)=\frac{2x^{-5}e^{\mathcal H_c(x)}}{Z_c},
\qquad x\in\mathcal X.
\label{e:critical-law}
\end{equation}
Moreover, any sequence of input distributions attaining capacity up to $o(1)$ bits per channel use converges weakly to $f_{X,c}(x)\,\dd x$.
\end{thm}

\begin{proof}
The implication in \eqref{e:lossregime1} follows directly from \eqref{e:coupling-loss}, and the forward implication in \eqref{e:lossregime3} follows from Lemma~\ref{lem:winding}. We next establish \eqref{e:lossregime2}, from which the reverse implication in \eqref{e:lossregime3} will also follow in conjunction with \eqref{e:lossregime1}.

In the critical regime $\beta/A\to c\in(0,\infty)$, define the normalized range estimate $\widehat X=(|y_\beta|/A)^{-1/2}$ and the phase-corrected normalized observation
\begin{equation}
V
\triangleq\frac{y_\beta}{A}e^{j\beta\widehat X}
=\left(X^{-2}+\frac{n}{A}e^{j\beta X}\right)
e^{j\beta(\widehat X-X)}.
\label{e:phase-correction}
\end{equation}
The coupling loss can be expressed as
\begin{align}
\Delta_{\rm cp}(A,\beta)
&=\mathcal C_1(A,\infty)-\mathcal C_1(A,\beta)\notag\\
&=\mathcal C_1(A,\infty)
-\sup_{F\in\mathcal P(\mathcal X)}
\frac{\mathcal H(y_\beta)-\mathcal H(n)}{\ln 2}\notag\\
&\!\overset{(a)}{=}\mathcal C_1(A,\infty)
-\frac{2\ln A+\sup_F\mathcal H(V)-\ln(\pi e)}{\ln 2}\notag\\
&\!\overset{(b)}{=}
\log_2[\pi(1-\tau^{-4})]
-\frac{\sup_F\mathcal H(V)}{\ln 2}+o(1),
\label{e:loss-entropy}
\end{align}
where (a) follows from the area-preserving property of the phase correction and $\mathcal H(n)=\ln(\pi e)$, and (b) follows from \eqref{e:annulus-growth}. It therefore suffices to establish
\begin{equation}
\lim_{A\to\infty}\sup_F\mathcal H(V)=\ln Z_c.
\label{e:entropy-sup}
\end{equation}
We establish \eqref{e:entropy-sup} by deriving matching upper and lower bounds, with the technical details of the convergence arguments provided in Appendix~\ref{app:critical-entropy}.

(i) \emph{Upper bound:} By compactness of $\mathcal X$, any sequence of input distributions admits a weakly convergent subsequence with limit $F_\infty$. Along such a subsequence, $V$ converges weakly to a limiting observation $V_\infty$, with convergence of the second moments. Conditional on the limiting input taking value $x$, $V_\infty$ has modulus $x^{-2}$ and the wrapped Gaussian phase defining $\mathcal H_c(x)$. Entropy upper semicontinuity then gives $\limsup_{A\to\infty}\mathcal H(V)\leq\mathcal H(V_\infty)$ along this subsequence. If $F_\infty$ admits a density $f_\infty$, the change of variables $(x,\eta)\mapsto x^{-2}e^{j\eta}$ yields
\begin{align}
\mathcal H(V_\infty)
&=-\int_1^\tau f_\infty(x)
\ln\frac{f_\infty(x)}{2x^{-5}e^{\mathcal H_c(x)}}\,\dd x\notag\\
&=\ln Z_c-D(f_\infty\Vert f_{X,c})\notag\\
&\leq\ln Z_c,
\label{e:critical-entropy}
\end{align}
where the second equality follows from \eqref{e:critical-law}, and equality in the inequality holds if and only if $f_\infty=f_{X,c}$ almost everywhere. If $F_\infty$ has a singular component, then $\mathcal H(V_\infty)=-\infty$. Applying this argument to a sequence of input distributions approaching the entropy supremum yields $\limsup_{A\to\infty}\sup_F\mathcal H(V)\leq\ln Z_c$.

(ii) \emph{Lower bound:} For any fixed continuous input density $f_X$ on $\mathcal X$, the entropy of the corrected observation converges to that of its limiting observation $V_\infty$. Consequently,
\begin{align}
\liminf_{A\to\infty}\sup_F\mathcal H(V)
&\geq\lim_{A\to\infty}\mathcal H(V)\notag\\
&\!\overset{(a)}{=}\mathcal H(V_\infty)\notag\\
&\!\overset{(b)}{=}\ln Z_c-D(f_X\Vert f_{X,c}),
\label{e:critical-entropy-lower}
\end{align}
where (a) follows from pointwise output density convergence and dominated convergence, and (b) follows from \eqref{e:critical-entropy}. Choosing $f_X=f_{X,c}$ establishes the matching lower bound, proving \eqref{e:entropy-sup} and the asymptotic optimality of the density in \eqref{e:critical-law}.

Substituting \eqref{e:entropy-sup} into \eqref{e:loss-entropy} establishes \eqref{e:lossregime2}, with $g_\tau(c)$ given by \eqref{e:criticalloss}. For every finite $c>0$, the wrapped Gaussian is nonuniform, since its first circular moment is $e^{-c^2x^6/16}>0$. Consequently, $\mathcal H_c(x)<\ln(2\pi)$ and hence $Z_c<\pi(1-\tau^{-4})$, implying $g_\tau(c)>0$.

Finally, for any asymptotically capacity-achieving input sequence, \eqref{e:entropy-sup} gives $\mathcal H(V)\to\ln Z_c$. By compactness of $\mathcal X$, entropy upper semicontinuity, and the unique equality condition in \eqref{e:critical-entropy}, every weak accumulation point must have density $f_{X,c}$ given by \eqref{e:critical-law}, establishing the claimed weak convergence.
\end{proof}

\begin{figure}[!t]
    \centering
    \begin{subfigure}[t]{.32\linewidth}
        \centering
        \includegraphics[width=.9\linewidth]{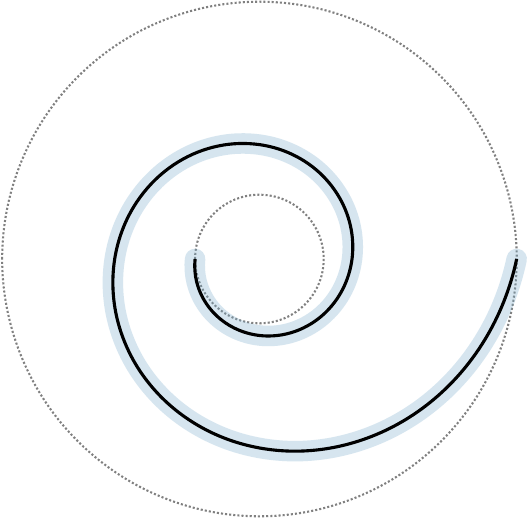}
        \includegraphics[width=\linewidth]{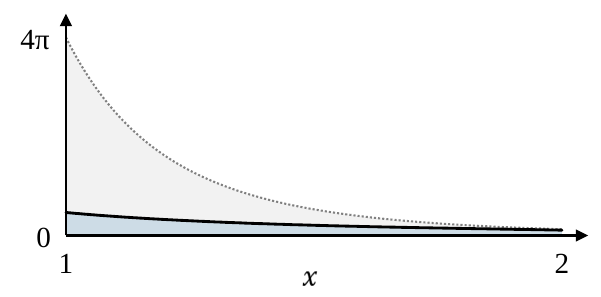}
        \caption{$c=0.5$}
        \label{fig:critical-sparse}
    \end{subfigure}\hfill
    \begin{subfigure}[t]{.32\linewidth}
        \centering
        \includegraphics[width=.9\linewidth]{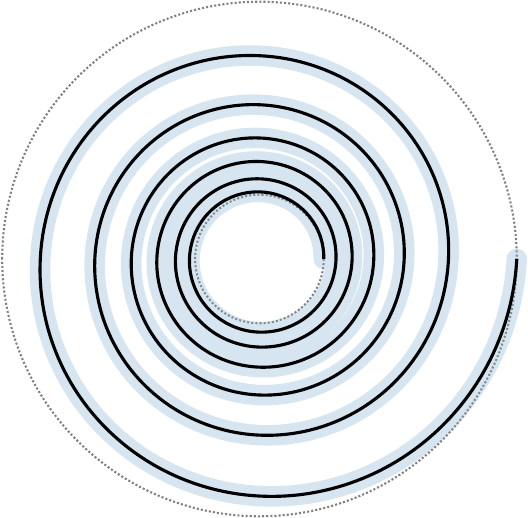}
        \includegraphics[width=\linewidth]{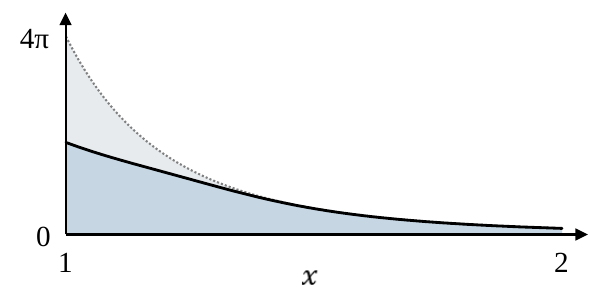}
        \caption{$c=2$}
        \label{fig:critical-partial}
    \end{subfigure}\hfill
    \begin{subfigure}[t]{.32\linewidth}
        \centering
        \includegraphics[width=.9\linewidth]{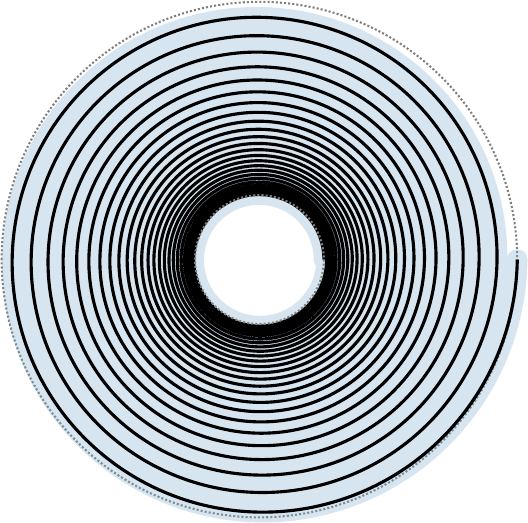}
        \includegraphics[width=\linewidth]{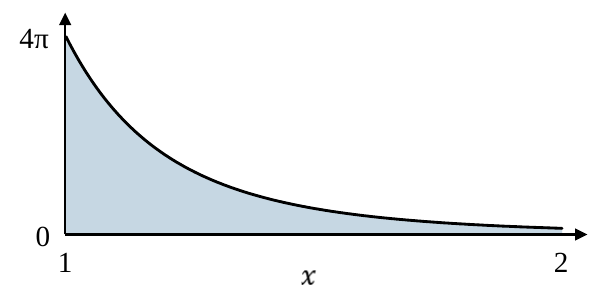}
        \caption{$c=8$}
        \label{fig:critical-dense}
    \end{subfigure}
    \caption{Effective signal geometry and area in Theorem~\ref{thm:critical} for $\tau=2$. The upper panels show the InSS curves with $A=6\pi$ and $\beta=cA$, with shaded bands indicating a common noise scale. The lower panels show the effective area integrand $2x^{-5}e^{\mathcal H_c(x)}$ and its full-annulus counterpart $4\pi x^{-5}$ (dashed). The indicated percentages represent the effective area ratios $2^{-g_\tau(c)}$.}
    \label{fig:critical}
\end{figure}

While the Gaussian-weighted volume $Z_s(\mathcal G)$ in~\eqref{e:volume} measures spatial extent through distance-based weighting, the effective area $Z_c$ in Theorem~\ref{thm:critical} is based on entropy-equivalent angular widths. Specifically, $e^{\mathcal H_c(x)}$ is the width of a uniform angular distribution having the same entropy as the limiting phase distribution after phase correction. As illustrated in Fig.~\ref{fig:critical}, increasing $c$ reduces the spacing between successive turns relative to the noise level, gradually filling the annulus in this effective sense. The lower panels show the corresponding area integrand $2x^{-5}e^{\mathcal H_c(x)}$, where $2x^{-5}$ accounts for the polar area element under the normalized range parametrization. The ratio of the effective area to the full annular area is
\begin{equation}
\frac{Z_c}{\pi(1-\tau^{-4})}=2^{-g_\tau(c)}.
\end{equation}
For $\tau=2$, this ratio increases from $24.7\%$ at $c=0.5$ to $74.9\%$ at $c=2$ and exceeds $99.9\%$ at $c=8$. Thus, although the limiting coupling loss is strictly positive for every finite $c$, it can be made arbitrarily small by choosing a sufficiently large but finite $c$.

Combining \eqref{e:lossregime2} and \eqref{e:criticalloss} with \eqref{e:annulus-growth} yields
\begin{align}
\mathcal C_1(A,\beta)
&=\mathcal C_1(A,\infty)-g_\tau(c)+o(1)\notag\\
&=\log_2\!\frac{A^2Z_c}{\pi e}+o(1).
\label{e:critical-rate}
\end{align}
Hence, the effective area determines the exact capacity offset, while its allocation across normalized ranges determines the asymptotically optimal input density.

The following corollary characterizes the dependence of these quantities on $c$ and quantifies the additional rate loss due to input distribution mismatch.

\begin{cor}[Properties of the critical-scale law]
\label{cor:critical}
The limiting coupling loss $g_\tau(c)$ is continuous and strictly decreasing, with
\begin{align}
g_\tau(c)
&=\log_2\frac{\sqrt{\pi/e}\,(1-\tau^{-4})}
{c(1-\tau^{-1})}+o(1),
&&c\to0^+,
\label{e:small-c}\\
g_\tau(c)
&\sim\frac{16e^{-c^2/8}}
{3(1-\tau^{-4})(\ln 2)c^2},
&&c\to\infty.
\label{e:large-c}
\end{align}
The corresponding input densities satisfy
\begin{align}
f_{X,c}(x)&\to\frac{x^{-2}}{1-\tau^{-1}},
&&c\to0^+,\notag\\
f_{X,c}(x)&\to\frac{4x^{-5}}{1-\tau^{-4}},
&&c\to\infty,
\label{e:radial-limits}
\end{align}
uniformly over $x\in\mathcal X$. 

Furthermore, in the critical regime $\beta/A\to c\in(0,\infty)$, any fixed input distribution $F$ with continuous density $f_X$ on $\mathcal X$ satisfies
\begin{align}
\mathcal C_1(A,\infty)&-\mathcal I_F(X;y_\beta)\notag\\
& =\underbrace{g_\tau(c)}_{\text{coupling loss}}
+\underbrace{\frac{D(f_X\Vert f_{X,c})}{\ln 2}}_{\text{distribution mismatch}}
+o(1),
\label{e:mismatch}
\end{align}
where $D(f_X\Vert f_{X,c})$ denotes the relative entropy in nats.
\end{cor}

\begin{proof}
By \eqref{e:criticalloss} and \eqref{e:critical-law}, the dependence of the limiting coupling loss and the asymptotically optimal input density on $c$ is determined by the wrapped Gaussian entropy $\mathcal H_c(x)$.

To establish the continuity and strict decrease of $g_\tau(c)$, it suffices to show that $\mathcal H_c(x)$ is jointly continuous in $(c,x)$ and strictly increasing in $c$. The former follows from the joint continuity of the wrapped Gaussian density. For the latter, note that for $0<c_1<c_2$, the wrapped Gaussian density associated with $c_2$ is the circular convolution of that associated with $c_1$ with a strictly positive wrapped Gaussian kernel. Since the original density is nonuniform for every finite $c_1>0$, strict concavity of entropy under this mixture of circular shifts yields $\mathcal H_{c_2}(x)>\mathcal H_{c_1}(x)$. Consequently, $Z_c$ increases strictly with $c$, whereas $g_\tau(c)$ decreases strictly.

We next characterize the behavior of $g_\tau(c)$ at both extremes of the critical scale using the entropy asymptotics established in Appendix~\ref{app:critical-asymptotics}. As $c\to0^+$, the effect of wrapping becomes asymptotically negligible, yielding
\begin{equation}
e^{\mathcal H_c(x)}
=\frac{c\sqrt{\pi e}}{2}x^3[1+o(1)]
\label{e:small-c-entropy}
\end{equation}
uniformly over $x\in\mathcal X$. Consequently,
\begin{align}
Z_c
&=2\int_1^\tau x^{-5}e^{\mathcal H_c(x)}\,\dd x\notag\\
&=c\sqrt{\pi e}\int_1^\tau x^{-2}\,\dd x[1+o(1)]\notag\\
&=c\sqrt{\pi e}(1-\tau^{-1})[1+o(1)].
\label{e:small-c-Z}
\end{align}
Substituting \eqref{e:small-c-Z} into \eqref{e:criticalloss} yields \eqref{e:small-c}.

As $c\to\infty$, the wrapped Gaussian density approaches the uniform circular density, with the entropy deficit satisfying
\begin{equation}
\ln(2\pi)-\mathcal H_c(x)
=e^{-c^2x^6/8}[1+O(e^{-c^2x^6/16})]
\label{e:large-c-entropy}
\end{equation}
uniformly over $x\in\mathcal X$. In terms of the coupling loss in \eqref{e:criticalloss}, this yields
\begin{align}
g_\tau(c)
&\overset{(a)}{\sim}\frac{4}{(1-\tau^{-4})\ln2}
\int_1^\tau x^{-5}
\left[1-\frac{e^{\mathcal H_c(x)}}{2\pi}\right]\dd x\notag\\
&\overset{(b)}{\sim}\frac{4}{(1-\tau^{-4})\ln2}
\int_1^\tau x^{-5}e^{-c^2x^6/8}\,\dd x\notag\\
&\overset{(c)}{\sim}
\frac{16e^{-c^2/8}}
{3(1-\tau^{-4})(\ln2)c^2},
\end{align}
where (a) follows from the first-order expansion of the logarithm, (b) uses \eqref{e:large-c-entropy} together with the first-order expansion of the exponential, and (c) follows from the asymptotic integral evaluation in Appendix~\ref{app:critical-asymptotics}, establishing \eqref{e:large-c}.

The same entropy asymptotics determine the limiting input densities in \eqref{e:radial-limits}. Specifically, the first limit follows by substituting \eqref{e:small-c-entropy} and \eqref{e:small-c-Z} into \eqref{e:critical-law}, whereas the second follows from \eqref{e:large-c-entropy}, which gives $e^{\mathcal H_c(x)}\to2\pi$ uniformly over $x\in\mathcal X$ and hence $Z_c\to\pi(1-\tau^{-4})$. Both density limits are uniform over $\mathcal X$.

Finally, the rate loss due to input distribution mismatch follows directly from the entropy characterization in Theorem~\ref{thm:critical}. For a fixed continuous input density $f_X$ in the critical regime, denote by $V_{F'}$ the corrected observation induced by an input distribution $F'$, with $V=V_F$. We have
\begin{align*}
&\mathcal C_1(A,\infty)-\mathcal I_F(X;y_\beta)\\
&=\Delta_{\rm cp}(A,\beta)
+\frac{\sup_{F'}\mathcal H(V_{F'})-\mathcal H(V)}{\ln2}\\
&=g_\tau(c)+\frac{D(f_X\Vert f_{X,c})}{\ln2}+o(1),
\end{align*}
where the last equality follows from \eqref{e:lossregime2}, \eqref{e:entropy-sup}, and \eqref{e:critical-entropy-lower}, establishing \eqref{e:mismatch}.
\end{proof}

\begin{figure}[!t]
\centering
\subfloat[]{\includegraphics[width=.33\linewidth]{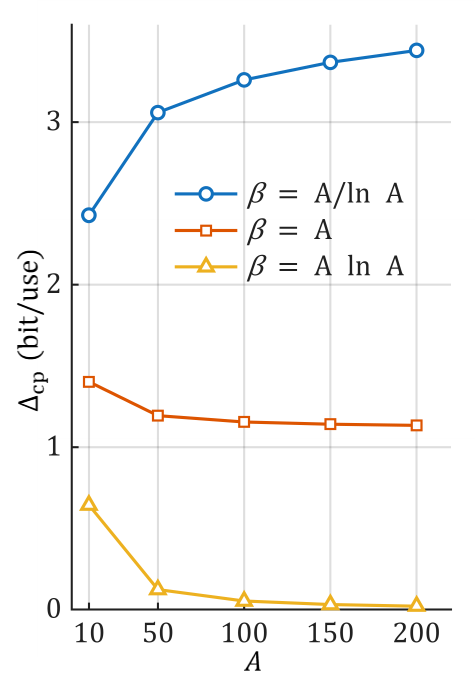}\hspace{0.05\linewidth}}
\subfloat[]{\includegraphics[width=.33\linewidth]{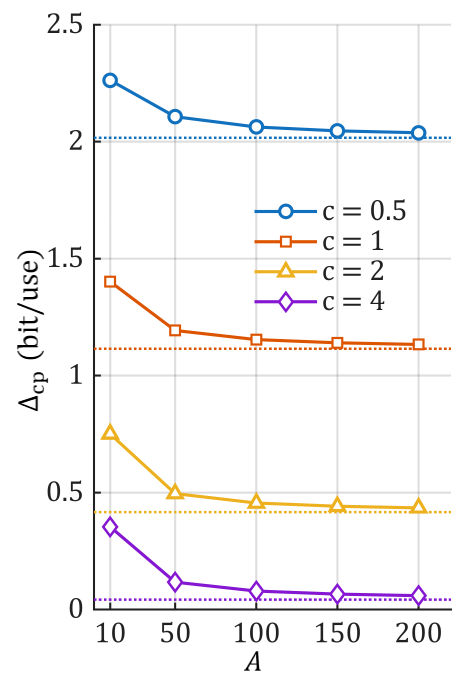}}
\caption{Capacity gap $\Delta_{\mathrm{cp}}$ versus amplitude $A$: (a) different winding-rate scalings $\beta(A)$; (b) critical scaling $\beta=cA$ for different $c$, with dashed lines indicating the corresponding asymptotic limits.}
\label{fig:couplingloss}
\end{figure}

Fig.~\ref{fig:couplingloss} illustrates the asymptotic behavior of the coupling loss characterized in Theorem~\ref{thm:critical} and Corollary~\ref{cor:critical}, from which we make the following observations.
\begin{itemize}[leftmargin=0.5cm]
    \item The three scaling laws in Fig.~\ref{fig:couplingloss}(a) attain the same capacity pre-log as the free-phase channel, yet exhibit distinct asymptotic coupling losses. The loss diverges for $\beta=A/\ln A$, converges to a positive constant for $\beta=A$, and vanishes for $\beta=A\ln A$. Thus, matching the capacity pre-log of a two-dimensional signal region does not necessarily imply asymptotic equality in capacity.
    \item As shown in Fig.~\ref{fig:couplingloss}(b), the numerical estimates approach the theoretical limits $g_{\tau=2}(c)$, which decrease with increasing $c$ and eventually vanish as $c\to\infty$, with diminishing absolute reductions at large $c$. The residual loss is predominantly concentrated in a range interval of width $O(c^{-2})$ near $x=1$, where the corrected phase variance is smallest and successive turns are most widely separated.
    \item The winding regimes characterize families of channels with jointly varying $A$ and $\beta$. At fixed geometry and wavelength, increasing $A$ alone leaves $\beta$ unchanged and hence leads to $\beta/A\to0$. The critical and faster winding regimes therefore require a corresponding change in the channel geometry or carrier wavelength.
\end{itemize}

\subsection{ Capacity at Fixed Winding}
\label{sec:fixed}

Throughout this subsection, we consider a fixed winding rate $\beta>0$. Varying the amplitude $A$ changes the resolution of the signal curve in noise without altering its normalized geometry. We therefore seek to characterize capacity beyond its asymptotic growth rate and identify the corresponding optimal input distributions in the low- and high-SNR regimes.

\begin{thm}[Low-SNR binary optimality]
\label{thm:binary}
The minimum enclosing circle of $\mathcal G_\beta$ has exactly two contact points, $h_\beta(1)$ and $h_\beta(x_\star)$, forming the endpoints of its diameter. The second contact range is given by $x_\star=\min\{\tau,x_{\rm d}\}$, where $x_{\rm d}$ is the unique solution in $(1,1+\pi/\beta)$ to
\begin{equation}
\cos[\beta(x-1)]+\frac{\beta x}{2}\sin[\beta(x-1)]
=x^{-2}.
\label{e:diameter-root}
\end{equation}
For every $0<A\leq A_0(\beta,\tau)$, the equiprobable binary input distribution
\begin{equation}
F_X=\frac12\delta_1+\frac12\delta_{x_\star}
\label{e:contactlaw}
\end{equation}
achieves capacity, i.e., $\mathcal C_1^{\mathrm{bin}}(A,\beta)=\mathcal I_{F_X}(X;y_\beta)$, with a sufficient threshold given by
\begin{equation}
A_0(\beta,\tau)=
\frac{\sqrt{2(1-\eta_\beta^2)}}
{|h_\beta(1)-h_\beta(x_\star)|},
\label{e:binary-threshold}
\end{equation}
where $\eta_\beta$ denotes the minimum ratio of the minor to major semiaxis among all ellipses enclosing $\mathcal G_\beta$ with the contact chord as their major axis.
\end{thm}

\begin{figure}[!t]
\centering
\includegraphics[width=.5\linewidth]{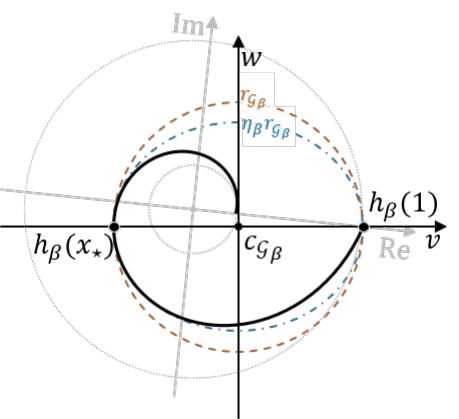}
\caption{Geometric characterization of low-SNR binary optimality. The minimum enclosing circle and the tight enclosing ellipse share the contact chord joining $h_\beta(1)$ and $h_\beta(x_\star)$, which are the two signal points of the optimal equiprobable binary input.}
\label{fig:enclosingcircle}
\end{figure}

\begin{proof}
We first characterize the contact points of the minimum enclosing circle of $\mathcal G_\beta$, which correspond to the maximizers of $|h_\beta(x)-c_{\mathcal G_\beta}|^2$ over $\mathcal X$, with $c_{\mathcal G_\beta}$ and $r_{\mathcal G_\beta}$ denoting the center and radius of the circle, respectively. At an interior contact point, the first-order optimality condition requires the radius vector to be normal to the signal curve, whereas the second-order condition yields $1-\kappa_\beta(x)r_{\mathcal G_\beta}\leq0$, where $\kappa_\beta(x)$ denotes the curvature of the signal curve at $h_\beta(x)$, given by
\begin{equation*}
\kappa_\beta(x)
=\frac{|\Im\{h_\beta'(x)^*h_\beta''(x)\}|}{|h_\beta'(x)|^3}
=\frac{\beta x^3(2+\beta^2x^2)}{(4+\beta^2x^2)^{3/2}}.
\end{equation*}
Since $\kappa_\beta(x)$ is strictly increasing in $x$, the osculating disks are strictly nested~\cite{ghys2013}.

The osculating disk at this contact point is therefore internally tangent to and contained in the enclosing circle. By strict nesting, all subsequent points of the signal curve lie strictly inside the enclosing circle. Hence, there is at most one contact point other than $h_\beta(1)$. The center of the minimum enclosing circle lies in the convex hull of its contact points~\cite{lim2022variance}. There must therefore be exactly two contact points, and they form a diameter. Consequently, $x_\star=\arg\max_{x\in\mathcal X}|h_\beta(x)-h_\beta(1)|^2$.

Direct differentiation gives
\begin{align*}
&\frac{x^3}{4}\frac{\dd}{\dd x}|h_\beta(x)-h_\beta(1)|^2\\
&\quad=\frac{x^3}{4}\frac{\dd}{\dd x}
\left(1+x^{-4}-2x^{-2}\cos[\beta(x-1)]\right)\\
&\quad=\cos[\beta(x-1)]
+\frac{\beta x}{2}\sin[\beta(x-1)]-x^{-2}.
\end{align*}
The right-hand side is strictly concave on $(1,1+\pi/\beta)$, vanishes at $x=1$ with a positive derivative, and is negative at $x=1+\pi/\beta$. Setting it to zero yields \eqref{e:diameter-root}, which admits a unique interior root $x_{\rm d}\in(1,1+\pi/\beta)$. Within the first half turn, the squared distance increases up to $x_{\rm d}$ and decreases thereafter.

Moreover, for any feasible $x>1+\pi/\beta$,
\begin{align*}
|h_\beta(x)-h_\beta(1)|
&\leq1+x^{-2}\\
&<1+(1+\pi/\beta)^{-2}\\
&=|h_\beta(1+\pi/\beta)-h_\beta(1)|.
\end{align*}
Combining these results gives $x_\star=\min\{\tau,x_{\rm d}\}$ and $r_{\mathcal G_\beta}=\frac12|h_\beta(1)-h_\beta(x_\star)|$.

By the equality conditions in \eqref{e:variance} in the proof of Theorem~\ref{thm:geom}, the maximum signal variance is attained precisely when 1) the input distribution is supported on the contact points and 2) its mean coincides with the center of the enclosing circle. Since the two contact points form a diameter, these conditions require equal probability at $1$ and $x_\star$, yielding the binary input distribution in \eqref{e:contactlaw}.

To establish \eqref{e:binary-threshold}, we construct an enclosing ellipse of $\mathcal G_\beta$ whose major axis coincides with the diameter of the minimum enclosing circle, as illustrated in Fig.~\ref{fig:enclosingcircle}. We first show that the ratio of the minor to the major semiaxis is strictly below one.

In Cartesian coordinates $(v,w)$ centered at $c_{\mathcal G_\beta}$ with the contact chord along the $v$-axis, write $r=r_{\mathcal G_\beta}$ for brevity. An ellipse with the prescribed major axis and semiaxis ratio $\eta$ is given by $\frac{v^2}{r^2}+\frac{w^2}{\eta^2r^2}\leq1$, from which the minimum enclosing semiaxis ratio is
\begin{equation}
\eta_\beta^2=
\sup_{(v,w)\in\mathcal G_\beta\setminus\{(\pm r,0)\}}
\frac{w^2}{r^2-v^2}.
\label{e:ellipse-ratio}
\end{equation}
By the local arc-length expansion, the quotient in \eqref{e:ellipse-ratio} approaches zero at a transverse contact and $1/[r\kappa_\beta(x)]$ at a tangential contact. The second-order optimality condition gives $r\kappa_\beta(x)\geq1$, with strict inequality since equality would imply that the osculating circle coincides with the minimum enclosing circle, contradicting the strict nesting of the osculating disks and the existence of two contact points. Since the quotient is strictly below one elsewhere, compactness and noncollinearity of $\mathcal G_\beta$ yield $0<\eta_\beta<1$.

Scaling by $A$ and normalizing the real noise variance to one yield the semiaxes $r_{\rm p}=\sqrt{2}Ar$ and $\eta_\beta r_{\rm p}$. For $r_{\rm p}\leq\sqrt{2}$, equal masses at the major-axis endpoints achieve the capacity of the ellipse whenever the left-hand side below exceeds half the squared minor semiaxis~\cite{dytso2024ellipse}. For $0<r_{\rm p}^2\leq1-\eta_\beta^2$, we have
\begin{equation*}
\frac{r_{\rm p}^2}{2}
-\E\ln\frac{\cosh[r_{\rm p}(n_1+r_{\rm p})]}
{\cosh(r_{\rm p}n_1)}
\overset{(a)}{>}\frac{r_{\rm p}^2}{2}(1-r_{\rm p}^2)
\geq\frac{\eta_\beta^2r_{\rm p}^2}{2},
\end{equation*}
where $n_1\sim\mathcal N(0,1)$ and (a) follows from the second-order Taylor bound for $\ln\cosh t$ together with the symmetry of $n_1$. Thus, the binary optimality criterion is satisfied whenever
\begin{equation*}
0<A
\leq\frac{\sqrt{1-\eta_\beta^2}}{\sqrt{2}r}
=\frac{\sqrt{2(1-\eta_\beta^2)}}
{|h_\beta(1)-h_\beta(x_\star)|}
=A_0(\beta,\tau),
\end{equation*}
which establishes \eqref{e:binary-threshold}. Since both major-axis endpoints of the enclosing ellipse belong to $\mathcal G_\beta$, the binary input distribution in \eqref{e:contactlaw} also achieves $\mathcal C_1(A,\beta)$ throughout this amplitude interval.
\end{proof}

\begin{cor}[High-SNR arc-length optimality]
\label{cor:arc}
As $A\to\infty$, the input distribution uniform with respect to signal arc length achieves capacity up to $o(1)$ bits per channel use, with normalized range density
\begin{equation}
f_X(x)=\frac{|h_\beta'(x)|}{ L_1 }
=\frac{x^{-3}\sqrt{4+\beta^2x^2}}{ L_1 },
\label{e:scalar-x}
\end{equation}
where $ L_1 $ is the arc length of $\mathcal G_\beta$.
Consequently, the arc length bound in Theorem~\ref{thm:geom} is asymptotically tight, giving $\mathcal C_1(A,\beta)=\log_2\!\frac{A L_1 }{\sqrt{\pi e}}+o(1)$.
\end{cor}

\begin{proof}
Since $|h_\beta(x)|=x^{-2}$ is strictly decreasing and $|h_\beta'(x)|>0$, the signal curve is a smooth, regular, simple arc that extends smoothly beyond its endpoints. The Fisher information of the unit-amplitude channel is $2|h_\beta'(x)|^2$, so the density in \eqref{e:scalar-x} is precisely the Jeffreys density.

For integer $A^2$, the normalized sum of $A^2$ conditionally independent unit-amplitude observations is a sufficient statistic with the same conditional distribution as $y_\beta$. For a regular one-dimensional model with the Jeffreys prior, the large-sample expansion of mutual information depends on the integral of the square root of the Fisher information~\cite{clarkebarron1994}. Here this gives
\begin{align*}
\mathcal I_F(X;y_\beta)
&=\frac12\log_2\frac{A^2}{2\pi e}
+\log_2\int_1^\tau\sqrt{2}|h_\beta'(x)|\,\dd x+o(1)\\
&=\log_2\frac{A L_1 }{\sqrt{\pi e}}+o(1).
\end{align*}
By monotonicity of mutual information in $A$, this expansion extends to arbitrary amplitudes by bounding $A$ between $\sqrt{\lfloor A^2\rfloor}$ and $\sqrt{\lceil A^2\rceil}$. Combining this achievable rate with \eqref{e:arc} establishes the desired result.
\end{proof}

Having characterized the effects of the winding rate $\beta$ and amplitude $A$ on capacity, we now examine the role of the range ratio $\tau$. Theorem~\ref{thm:binary} and Corollary~\ref{cor:arc} reveal that extending the feasible range has different implications at low and high SNR. For a fixed $\beta>0$, increasing $\tau$ beyond $x_{\rm d}$ leaves both the minimum enclosing circle and the optimal low-SNR binary input unchanged. In contrast, the signal arc length increases strictly with $\tau$, yielding a larger high-SNR capacity offset. To quantify this gain, we evaluate the arc length in closed form as
\begin{align}
 L_1 
&=\int_1^\tau\frac{\sqrt{4+\beta^2x^2}}{x^3}\,\dd x
=\int_{1/\tau}^1\sqrt{\beta^2+4t^2}\,\dd t\notag\\
&=\left[
\frac{t}{2}\sqrt{\beta^2+4t^2}
+\frac{\beta^2}{4}\operatorname{arsinh}\frac{2t}{\beta}
\right]_{1/\tau}^1.
\label{e:arc-closed}
\end{align}

\begin{figure}[!t]
    \centering
    \includegraphics[width=.95\linewidth]{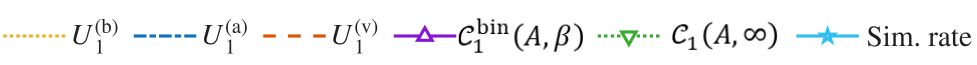}
    \subfloat[$\!\! \tau \! = \! 1.5, \beta \! = \! 10 \pi$]{\includegraphics[width=.32\linewidth]{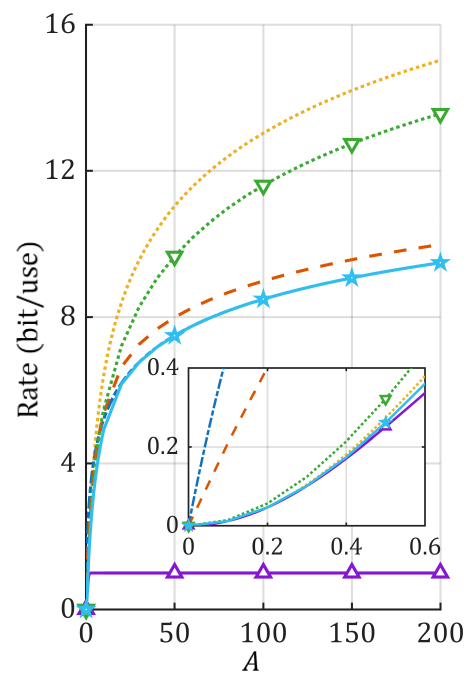}\label{fig:bounds-a}} 
    \subfloat[$\!\! \tau \! = \! 1.5, \beta \! = \! 100 \pi$]{\includegraphics[width=.32\linewidth]{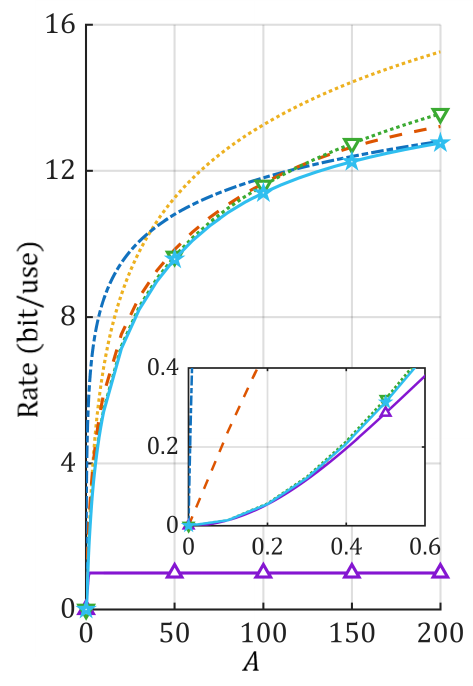}\label{fig:bounds-b}} 
    \subfloat[$\!\! \tau \! = \! 1.5, \beta \! = \! 1000 \pi$]{\includegraphics[width=.32\linewidth]{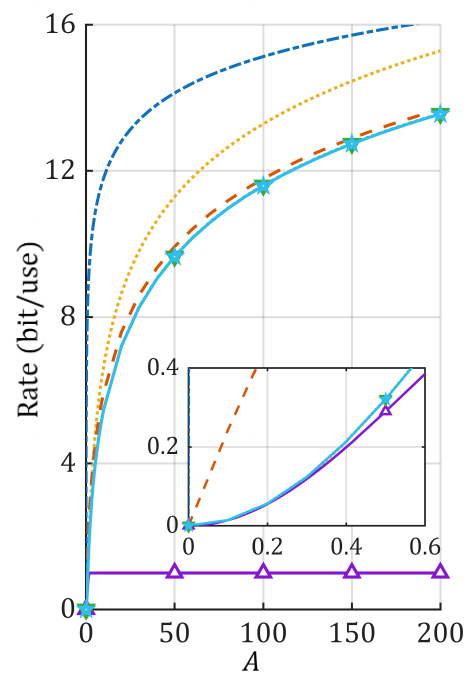}\label{fig:bounds-c}}
    \par\vspace{2pt}
    \subfloat[$\!\! \tau \! = \! 2, \beta \! = \! 10 \pi$]{\includegraphics[width=.32\linewidth]{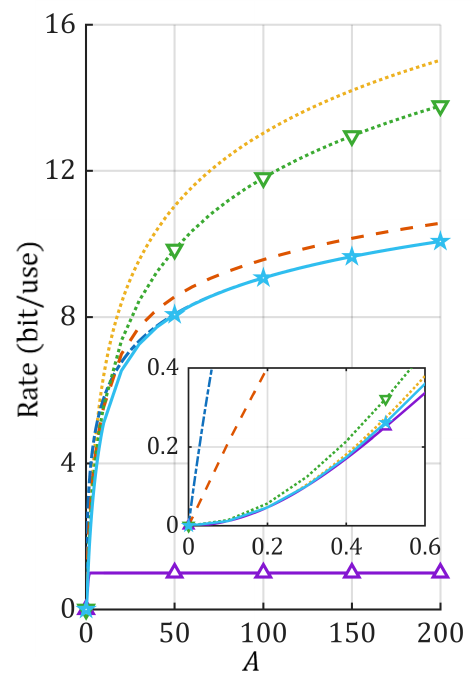}\label{fig:bounds-d}} 
    \subfloat[$\!\! \tau \! = \! 2, \beta \! = \! 100 \pi$]{\includegraphics[width=.32\linewidth]{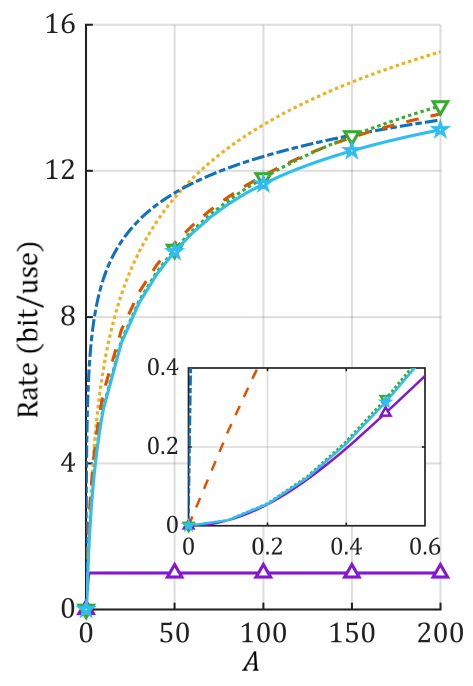}\label{fig:bounds-e}} 
    \subfloat[$\!\! \tau \! = \! 2, \beta \! = \! 1000 \pi$]{\includegraphics[width=.32\linewidth]{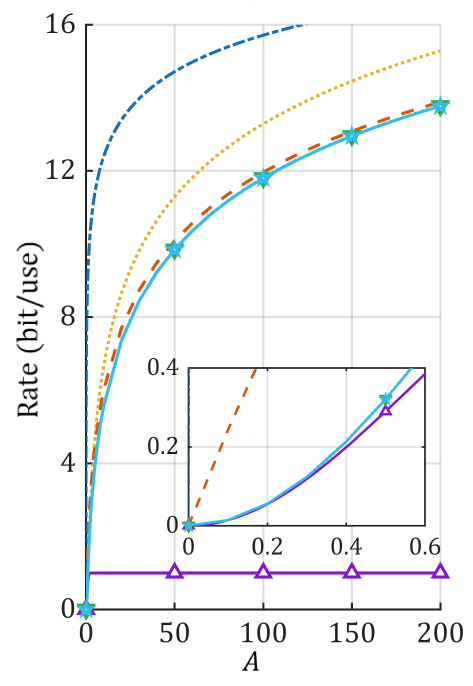}\label{fig:bounds-f}}
    \caption{Simulated rates, geometric capacity bounds, binary input rates, and free-phase benchmarks for different range ratios $\tau$ and winding rates $\beta$. Insets highlight the low-SNR regime.}
    \label{fig:scalarrates}
\end{figure}

Using the KKT-residual-based codebook optimization method described in Section~\ref{sec:physical}, we numerically evaluate the achievable rates for $\tau\in\{1.5,2\}$ and $\beta\in\{10\pi,100\pi,1000\pi\}$, as shown in Fig.~\ref{fig:scalarrates}. The simulated rates are compared with the geometric bounds $U_1^{\rm(b)}$, $U_1^{\rm(a)}$, and $U_1^{\rm(v)}$ in Theorem~\ref{thm:geom}, with $r_{\mathcal G_\beta}$ and $L_1$ obtained from Theorem~\ref{thm:binary} and Corollary~\ref{cor:arc}, respectively. We also include the binary input rate $\mathcal C_1^{\rm bin}(A,\beta)$ from Theorem~\ref{thm:binary} and a numerical estimate of the free-phase capacity $\mathcal C_1(A,\infty)$ introduced in Theorem~\ref{thm:growth}. This result provides the following insights.
\begin{itemize}[leftmargin=0.5cm]
    \item \emph{Tightness of geometric bounds.} At low SNR, the enclosing-ball bound $U_1^{\rm(b)}$ closely matches with the simulated rates. At higher SNR, the relative tightness of the arc-length and volume bounds depends on the ratio $\beta/A$. For relatively small $\beta/A$, successive spiral turns are well resolved, and the arc-length bound $U_1^{\rm(a)}$ becomes tight. As $\beta/A$ increases, adjacent turns become indistinguishable at the noise scale, and the volume bound $U_1^{\rm(v)}$ more tightly captures the resulting effective two-dimensional signal geometry.
    \item \emph{Limiting capacity regimes.} At sufficiently small $A$, the binary input rate $\mathcal C_1^{\rm bin}(A,\beta)$ coincides with the simulated rate. As $\beta$ increases relative to $A$, the simulated rates approach the free-phase capacity $\mathcal C_1(A,\infty)$. In particular, for $\beta=1000\pi$, the gap to the numerical free-phase benchmark remains below $0.01$ bits per channel use at all sampled amplitudes. This illustrates the asymptotic exactness of the free-phase capacity in the rapid-winding regime.
    \item \emph{Effect of the range ratio.} Increasing $\tau$ from $1.5$ to $2$ has negligible impact on the low-SNR rates, since neither the minimum enclosing circle nor the optimal binary input changes. At higher SNR, the additional physical states increase both the signal arc length and the attainable annular area. At $A=200$, increasing $\tau$ yields a rate gain of approximately $0.58$ bits per channel use for $\beta=10\pi$, compared with $0.22$ bits per channel use for $\beta=1000\pi$. These gains reflect the logarithmic dependence of capacity on arc length and annular area, respectively.
\end{itemize}

\subsection{Extension to Generalized Spirals}
\label{sec:curves}
The preceding capacity analysis is based on the specific signal set $\mathcal G_\beta$ induced by coherent state encoding. A natural question is whether the resulting capacity laws extend to more general signal geometries with coupled amplitude and phase. Within the Gaussian channel framework, we therefore consider a broader class of signal sets of the form $\mathcal G=\{r(x)e^{-j\beta\psi(x)}:x\in\mathcal X\}$, where $r(x)$ and $\psi(x)$ characterize the amplitude and phase profiles, respectively. The following theorem establishes which of the preceding capacity results extend to this class of channels.
\begin{thm}[Capacity of generalized spirals]
\label{cor:curves}
Consider a generalized spiral
$\mathcal G=\{r(x)e^{-j\beta\psi(x)}:x\in\mathcal X\}$,
where $r$ and $\psi$ are strictly monotone and bi-Lipschitz on
$\mathcal X=[1,\tau]$, with $r(\mathcal X)=[a,b]$ and $0<a<b$.
The real-amplitude and free-phase benchmarks are defined as before with amplitude range $[a,b]$.
The following results hold.

\begin{enumerate}[label=\textup{(\arabic*)},leftmargin=*,itemsep=.25em]

\item \emph{Extension of Theorem~\ref{thm:growth}: Capacity growth.}
The capacity ordering in \eqref{e:order} and the scaling laws in
\eqref{e:spiral-growth}, \eqref{e:phase-gain}, and
\eqref{e:coupling-loss} remain valid, with remainder constants
depending only on $r$, $\psi$, and $\mathcal X$.
The benchmark capacity expansions in \eqref{e:real-growth} and
\eqref{e:annulus-growth} generalize to
\begin{align*}
\mathcal C_1(A,0)
&=\log_2\frac{A(b-a)}{\sqrt{\pi e}}+O(A^{-1}),\\
\mathcal C_1(A,\infty)
&=\log_2\frac{A^2(b^2-a^2)}{e}+o(1).
\end{align*}

\item \emph{Extension of Lemma~\ref{lem:winding}: Finite-amplitude coupling loss.}
For $\beta|\psi(\tau)-\psi(1)|\geq 2\pi$, the coupling loss bound
in \eqref{e:winding-gap} generalizes to
\begin{equation}
0\leq\Delta_{\rm cp}
\leq\frac{4\pi A\min\{Ab,1\}}{\beta\ln 2}
\operatorname{Lip}(r\circ\psi^{-1}),
\label{e:general-winding-gap}
\end{equation}
where $\operatorname{Lip}(r\circ\psi^{-1})$ denotes the Lipschitz
constant of the amplitude profile parameterized by $\psi$, i.e.,
$\operatorname{Lip}(r\circ\psi^{-1})
=\sup_{\substack{x,x'\in\mathcal X\\x\ne x'}}
\frac{|r(x)-r(x')|}{|\psi(x)-\psi(x')|}$.

\item \emph{Extension of Theorem~\ref{thm:critical}: Critical-scale capacity.}
Suppose further that $\varphi=\psi\circ r^{-1}$ admits a $C^2$
extension to a neighborhood of $[a,b]$. The three coupling loss
regimes remain valid as $A\to\infty$.
In the critical regime $\beta/A\to c\in(0,\infty)$, denote by
$\mathcal H_c(\rho)$ the circular differential entropy in nats
of $\mathcal N(0,c^2|\varphi'(\rho)|^2/2)$ wrapped onto
$[-\pi,\pi)$. The limiting coupling loss in
\eqref{e:criticalloss} generalizes to
\begin{equation}
\lim_{A\to\infty}\Delta_{\rm cp}(A,\beta)
=g_\varphi(c)
=\log_2\frac{\pi(b^2-a^2)}{Z_c}>0,
\end{equation}
where $Z_c=\int_a^b\rho e^{\mathcal H_c(\rho)}\,\dd\rho$
represents the effective area of the generalized spiral at the
critical scale. The corresponding capacity expansion retains
the form in \eqref{e:critical-rate} with $Z_c$ defined above.

\item \emph{Extension of Theorem~\ref{thm:critical} and Corollary~\ref{cor:critical}: Asymptotically optimal input distribution.}
Under the critical-scale conditions in (3), the asymptotically
optimal input density in \eqref{e:critical-law} generalizes to
\begin{equation}
f_{X,c}(x)
=\frac{r(x)|r'(x)|e^{\mathcal H_c(r(x))}}{Z_c}
\end{equation}
almost everywhere on $\mathcal X$. This density achieves capacity up to $o(1)$ bits per channel use, and every sequence of input distributions achieving capacity up to $o(1)$ bits converges weakly to $f_{X,c}(x)\,\dd x$. For any fixed input distribution inducing a continuous radial density, the rate loss characterization in \eqref{e:mismatch} remains valid with $g_\tau(c)$ replaced by $g_\varphi(c)$ and $f_{X,c}$ defined above.
\end{enumerate}
\end{thm}

\begin{proof}
\noindent(1). Since the modulus map contracts pairwise distances and the free-phase annulus contains $\mathcal G$, the argument establishing \eqref{e:order} directly gives the capacity ordering. Moreover, for any $x,x'\in\mathcal X$,
\begin{align*}
&|r(x)e^{-j\beta\psi(x)}-r(x')e^{-j\beta\psi(x')}|^2\\
&=|r(x)-r(x')|^2
+4r(x)r(x')\sin^2\frac{\beta(\psi(x)-\psi(x'))}{2}.
\end{align*}
Since $r\circ\psi^{-1}$ is bi-Lipschitz and $0<a\leq r(x)\leq b$, an affine reparameterization of $\psi(\mathcal X)$ onto $[1,\tau]$, together with a corresponding constant rescaling of $\beta$, makes these pairwise distances comparable to those of the original spiral, with comparison constants independent of $\beta$. The packing arguments in the proof of Theorem~\ref{thm:growth} therefore yield the same capacity lower bound up to an additive constant. Since the arc length  $L_1$ of $\mathcal G$ is $O(1+\beta)$, the ball and arc length bounds in Theorem~\ref{thm:geom} yield the corresponding upper bound. The benchmark capacity expansions follow from the same arguments establishing \eqref{e:real-growth} and \eqref{e:annulus-growth}, with interval length $A(b-a)$ and annular area $\pi A^2(b^2-a^2)$, respectively.

\noindent(2). Under the full-turn condition, every signal $g=r(x)e^{j\theta}$ in the free-phase annulus admits a phase-matched signal $g'=r(x')e^{-j\beta\psi(x')}$ on $\mathcal G$ satisfying $|\psi(x)-\psi(x')|\leq 2\pi/\beta$. Consequently,
\begin{align*}
|g-g'|
&=|r(x)-r(x')|\\
&\leq\operatorname{Lip}(r\circ\psi^{-1})
|\psi(x)-\psi(x')|\\
&\leq\frac{2\pi}{\beta}\operatorname{Lip}(r\circ\psi^{-1}).
\end{align*}
Since both signal sets are contained in the disk of radius $b$ centered at the origin, applying Lemma~\ref{lem:stability} as in the proof of Lemma~\ref{lem:winding} establishes \eqref{e:general-winding-gap}.

\noindent(3). The bi-Lipschitz continuity and $C^2$ regularity of $\varphi$ ensure that $\min_{\rho\in[a,b]}|\varphi'(\rho)|>0$. The phase correction in \eqref{e:phase-correction} and the subsequent entropy analysis in the proof of Theorem~\ref{thm:critical} therefore apply directly to the radial parameterization of $\mathcal G$, yielding the stated effective area $Z_c$, critical-scale capacity, and limiting coupling loss. Since the wrapped Gaussian has a nonzero first cosine moment $e^{-c^2|\varphi'(\rho)|^2/4}$, its angular distribution is nonuniform for every finite $c>0$. Hence,
\begin{equation*}
Z_c<2\pi\int_a^b\rho\,\dd\rho=\pi(b^2-a^2),
\end{equation*}
which establishes $g_\varphi(c)>0$. The divergent and vanishing coupling loss regimes follow from \eqref{e:coupling-loss} and \eqref{e:general-winding-gap}, respectively. Conversely, whenever $\beta/A$ fails to tend to infinity, there exists a subsequence along which $\beta/A$ converges to a finite limit, yielding either a divergent or a strictly positive limiting coupling loss.

\noindent(4). The same entropy maximization argument establishes $\rho e^{\mathcal H_c(\rho)}/Z_c$ as the asymptotically optimal radial density and the unique weak limit of all asymptotically capacity-achieving radial distributions. The change of variables $\rho=r(x)$ gives the stated input density and, by the bi-Lipschitz continuity of $r$, the corresponding weak convergence of input distributions. Finally, the entropy convergence for continuous radial densities and the invariance of relative entropy under this change of variables establish the generalized rate loss characterization in \eqref{e:mismatch}.
\end{proof}

Corollary~\ref{cor:curves} establishes that the capacity scaling laws and the three coupling loss regimes extend to generalized spirals. For fixed amplitude and phase profiles, the growth of the total phase span relative to $A$ determines the coupling loss regime, whereas the exact critical-scale capacity further depends on the distribution of winding across radii.

To isolate the effect of the local winding profile, consider two generalized spirals on the same radial interval $[a,b]$ with mirrored winding profiles satisfying
\begin{equation*}
|\varphi_-'(\rho)|=|\varphi_+'(a+b-\rho)|,
\end{equation*}
where $|\varphi_+'(\rho)|$ is strictly increasing with $\rho$. Both curves have the same total phase span, but $\varphi\_+$ produces denser winding at larger radii and $\varphi\_-$ does the opposite. Since the circular entropy of a wrapped Gaussian increases strictly with its variance, $\mathcal H_{c,+}(\rho)$ increases strictly with $\rho$ and $\mathcal H_{c,-}(\rho)=\mathcal H_{c,+}(a+b-\rho)$. This leads to the following observations.

\begin{itemize}[leftmargin=0.5cm]
\item \emph{Coupling loss:} The difference between the effective areas of the two curves satisfies
\begin{align*}
&Z_{c,+}-Z_{c,-}\\
&=\int_{(a+b)/2}^b (2\rho-a-b)
\left[e^{\mathcal H_{c,+}(\rho)}
-e^{\mathcal H_{c,-}(\rho)}\right]\dd\rho>0.
\end{align*}
Consequently, $g_{\varphi_+}(c)<g_{\varphi_-}(c)$ for every finite $c>0$, since winding at larger radii contributes more to the effective area.

\item \emph{Optimal input distribution:} The ratio of the asymptotically optimal radial densities satisfies
\begin{equation*}
\frac{f_{c,+}(\rho)}{f_{c,-}(\rho)}
=\frac{Z_{c,-}}{Z_{c,+}}
e^{\mathcal H_{c,+}(\rho)-\mathcal H_{c,-}(\rho)},
\end{equation*}
which increases strictly with $\rho$. Thus, the curve with denser winding at larger radii assigns more limiting probability to every outer radial interval.
\end{itemize}
\section{Capacity of Vector InSS Channels}
\label{sec:array}
Beyond the amplitude and phase information available from scalar observations, the ULA introduced in Section~\ref{sec:channel} provides directional information through the relative phases across its receive elements. As a benchmark, we assume perfect transmit beam alignment, which can be approximated in practice through beam sweeping. The matched beamformer $\bm w(x)=\bm a^*(u(x))/\sqrt M$ maximizes coherent combining at the agent, yielding a constant transmit amplitude gain of $\sqrt M$ across all feasible states. Accordingly, \eqref{e:ula} reduces to
\begin{equation}
\bm y=A\sqrt M\,h_\beta(X)\bm a(u(X))+\bm n=A\bm\mu(X)+\bm n.
\label{e:matched}
\end{equation}
The directional sensitivity of the ULA is characterized by its electrical aperture $k\sigma_p$, where $\sigma_p=d\sqrt{(M^2-1)/12}$ is the root-mean-square aperture, yielding $\|\partial_u\bm a(u)\|^2=M(k\sigma_p)^2$. Under this benchmark, this section characterizes the capacity gains enabled by full-array reception.

\subsection{Capacity Bounds and Scaling}
% \label{sec:local}
To understand how directional information enhances capacity, we examine the local sensitivity of capacity to variations in the feasible range. By characterizing the leading-order dependence of capacity on the range interval width, the following theorem reveals how the directional contribution varies with the location of the interval relative to broadside.

\begin{thm}[Local capacity scaling]
\label{thm:local}
For fixed $A$, $\beta$, and array geometry, consider a subinterval of $\mathcal X$ of width $\delta$ with a fixed endpoint $x_0$. Denote the corresponding scalar and full-array capacities by $\mathcal C_{1,\rm loc}(A,\beta)$ and $\mathcal C_{M,\rm loc}(A,\beta)$, respectively. The following results hold as $\delta\to0^+$.
\begin{enumerate}[label=\textup{(\arabic*)},leftmargin=*,itemsep=.25em]
\item \emph{Starting at broadside:} For $u(1)=0$ and $k\sigma_p>0$, the scalar and full-array capacities over $[1,1+\delta]$ scale quadratically and linearly with $\delta$, respectively:
\begin{align}
\mathcal C_{1,\rm loc}(A,\beta)
&=\frac{A^2(4+\beta^2)}{4\ln2}\delta^2+o(\delta^2),
\label{e:broadside1}\\
\mathcal C_{M,\rm loc}(A,\beta)
&=\frac{(MAk\sigma_p)^2}{2\ln2}\delta+o(\delta).
\label{e:broadside2}
\end{align}
Consequently, $\frac{\mathcal C_{M,\rm loc}(A,\beta)}
{\mathcal C_{1,\rm loc}(A,\beta)}
\sim\frac{2M^2(k\sigma_p)^2}{(4+\beta^2)\delta}$.

\item \emph{Away from broadside:} For $u(x_0)\ne0$, both capacities scale quadratically with $\delta$:
\begin{align}
\mathcal C_{1,\rm loc}(A,\beta)
&=\frac{A^2|h'_\beta(x_0)|^2}{4\ln2}\delta^2+o(\delta^2),
\label{e:local-scalar}\\
\mathcal C_{M,\rm loc}(A,\beta)
&=\frac{(MA)^2\delta^2}{4\ln2}
\Big[|h'_\beta(x_0)|^2\label{e:local-array}\\
&\quad+x_0^{-4}\big(k\sigma_p u'(x_0)\big)^2\Big]+o(\delta^2).\notag
\end{align}
Consequently, $\frac{\mathcal C_{M,\rm loc}(A,\beta)}
{\mathcal C_{1,\rm loc}(A,\beta)}
\to M^2\left[1+
\frac{x_0^{-4}(k\sigma_p u'(x_0))^2}
{|h'_\beta(x_0)|^2}\right]$.
\end{enumerate}
\end{thm}

\begin{proof}
For either the scalar or full-array channel, parameterize the local input as $X=x_0\pm\delta T$ with $T\in[0,1]$, where the sign is fixed by the interval under consideration, and denote its capacity by $\mathcal C_{\rm loc}$. Suppose the mean increment satisfies
\begin{equation*}
A[\bm\mu(x_0\pm\delta t)-\bm\mu(x_0)]
=\bm b\delta^\nu t^\nu+o(\delta^\nu)
\end{equation*}
uniformly in $t\in[0,1]$, with $\nu>0$. Denote by $F_{\rm e}$ the input distribution assigning equal probability to the two endpoints. We have
\begin{align}
\frac{\|\bm b\|^2}{4\ln2}+o(1)
&\!\overset{\mathrm{(a)}}{=}
\frac{\mathcal I_{F_{\rm e}}(X;\bm y)}{\delta^{2\nu}}
\leq\frac{\mathcal C_{\rm loc}}{\delta^{2\nu}}\notag\\
&\!\overset{\mathrm{(b)}}{\leq}
\frac{A^2\sup_F\E_F\|\bm\mu(X)-\E_F\bm\mu(X)\|^2}
{\delta^{2\nu}\ln2}\notag\\
&=\frac{\|\bm b\|^2}{\ln2}\sup_F\Var_F(T^\nu)+o(1)\notag\\
&\!\overset{\mathrm{(c)}}{=}\frac{\|\bm b\|^2}{4\ln2}+o(1),
\label{e:local-rate}
\end{align}
where projection onto the line joining the two endpoint means gives a sufficient statistic with noise variance $1/2$ and mean separation $\|\bm b\|\delta^\nu+o(\delta^\nu)$. The real I--MMSE identity at zero SNR then gives (a). For (b), the expected conditional divergence to a Gaussian output law with mean $A\E_F\bm\mu(X)$ and the same noise covariance bounds the mutual information from above. Step (c) uses the fact that $F_{\rm e}$ maximizes the variance of $T^\nu\in[0,1]$. The uniform mean expansion ensures that the remainder in the variance bound is uniform over $F$. Consequently,
\begin{equation*}
\mathcal C_{\rm loc}
=\frac{\|\bm b\|^2}{4\ln2}\delta^{2\nu}
+o(\delta^{2\nu}).
\end{equation*}
It remains to identify $\nu$ and $\|\bm b\|^2$ for the respective channel geometries.

\emph{At broadside}, $D_{\min}=R$. With $z=x-1$, expanding the direction cosine and the scalar signal gives
\begin{align*}
u(1+z)&=\pm\sqrt{2z}+O(z^{3/2}),\\
h_\beta(1+z)&=h_\beta(1)[1-(2+j\beta)z+O(z^2)].
\end{align*}
The scalar mean increment is therefore
\begin{equation*}
A[h_\beta(1+z)-h_\beta(1)]
=-Ah_\beta(1)(2+j\beta)z+O(z^2),
\end{equation*}
yielding $\nu=1$ and $\|\bm b\|^2=A^2(4+\beta^2)$. For the full-array channel, expanding the steering vector at $u=0$ in \eqref{e:matched} gives
\begin{align*}
&A[\bm\mu(1+z)-\bm\mu(1)]\\
&=\pm A\sqrt{2M}h_\beta(1)(\partial_u\bm a)(0)\sqrt z+O(z).
\end{align*}
Since $\|\partial_u\bm a\|^2=M(k\sigma_p)^2$, we obtain $\nu=1/2$ and $\|\bm b\|^2=2(MAk\sigma_p)^2$. Substituting these results into \eqref{e:local-rate} establishes \eqref{e:broadside1} and \eqref{e:broadside2}.

\emph{Away from broadside}, both signal curves are differentiable at $x_0$, yielding $\nu=1$ and $\|\bm b\|^2$ equal to the squared norm of the corresponding mean derivative. For the scalar channel, $\|\bm b\|^2=A^2|h'_\beta(x_0)|^2$. For the full-array channel, differentiating \eqref{e:matched} yields
\begin{align*}
\|A\bm\mu'(x)\|^2
&=MA^2\big\|h'_\beta\bm a+h_\beta(\partial_u\bm a)u'\big\|^2\\
&\!\overset{\mathrm{(a)}}{=}(MA)^2
\big[|h'_\beta|^2+x^{-4}(k\sigma_p u')^2\big],
\end{align*}
where (a) follows from $\bm a^H\partial_u\bm a=0$ for the centered array and $\|\partial_u\bm a\|^2=M(k\sigma_p)^2$. Evaluating these squared norms at $x_0$ and substituting them into \eqref{e:local-rate} establishes \eqref{e:local-scalar} and \eqref{e:local-array}.
\end{proof}

Theorem~\ref{thm:local} reveals that directional information enhances not only the leading-order coefficient of capacity but also, at broadside, its scaling order with respect to the range interval width. To extend this local characterization to the full feasible range, we consider the geometry of the entire signal curve $\mathcal G=\bm\mu(\mathcal X)$. Integrating the signal speed derived in the proof of Theorem~\ref{thm:local} gives its unit-amplitude arc length
\begin{equation}
 L_M =M\int_1^\tau
\sqrt{|h'_\beta(x)|^2+x^{-4}(k\sigma_p u'(x))^2}\,\dd x.
\end{equation}
This expression captures the accumulated contributions of range and directional variations to the signal geometry.

Another question is how far rapid winding can relax the geometric constraints of the array channel. Unlike the scalar case, relaxing the common phase leaves the coupling between range and array direction intact. We therefore introduce the common-phase surface
\begin{equation}
\mathcal S_M=\{e^{j\theta}\bm\mu(x):x\in\mathcal X,\,
\theta\in[0,2\pi)\},
\end{equation}
which generalizes the free-phase annulus in the scalar case. Based on these geometric characterizations, the following theorem establishes capacity bounds.

\begin{thm}[Array capacity bounds and asymptotics]
\label{thm:array}
For the array channel in \eqref{e:matched}, the following results hold.

\begin{enumerate}[label=\textup{(\arabic*)},leftmargin=*,itemsep=.25em]
\item \emph{Geometric bounds:} In addition to the geometric capacity bounds in Theorem~\ref{thm:geom}, the common-phase surface gives the upper bound
\begin{equation}
\mathcal C_M(A,\beta)\leq C_M(\mathcal S_M).
\label{e:array-bound}
\end{equation}
\item \emph{Low-SNR optimality:} As $A\to0^+$, the enclosing-ball bound in \eqref{e:ball} is tight up to $o(A^2)$. A fixed input distribution attains this order if and only if both inequalities in \eqref{e:variance} hold with equality. Such a distribution exists with at most $2M+1$ mass points.

\item \emph{High-SNR optimality:} For a smooth, regular, simple signal curve of positive tubular radius traced once, Corollary~\ref{cor:arc} extends to array observations: an input uniform in signal arc length achieves the arc-length bound in \eqref{e:arc} up to $o(1)$ bits as $A\to\infty$.

\item \emph{Rapid-winding limit:} For fixed array geometry, the rapid-winding limit and the corresponding high-SNR capacity expansion satisfy
\begin{align}\label{e:CSm}
\lim_{\beta\to\infty}\mathcal C_M(A,\beta)
& = C_M(\mathcal S_M)\\
&\!\overset{\mathrm{(a)}}{=}
\log_2\frac{A^2\operatorname{Area}(\mathcal S_M)}{\pi e}+o(1),\notag
\end{align}
where (a) holds as $A\to\infty$ after taking the limit in $\beta$ for fixed $A>0$. For $M=1$, $\mathcal S_1=\mathcal G_\infty$, recovering the free-phase capacity limit in Lemma~\ref{lem:winding} and the capacity expansion in \eqref{e:annulus-growth}.
\end{enumerate}
\end{thm}

\begin{proof}
\noindent(1). Since $\mathcal G\subseteq\mathcal S_M$, the capacity ordering induced by signal set inclusion directly establishes \eqref{e:array-bound}.

\noindent(2). For any fixed input distribution $F$, the leading term of mutual information at low SNR is proportional to the total signal variance. Thus,
\begin{align*}
\mathcal I_F(X;\bm y)
&=\frac{A^2}{\ln2}\E_F\|\bm\mu(X)-\E_F\bm\mu(X)\|^2+o(A^2)\\
&\leq\frac{A^2r_{\mathcal G}^2}{\ln2}+o(A^2),
\end{align*}
where the leading-order inequality is tight precisely when both inequalities in \eqref{e:variance} hold with equality. The center $\bm c_{\mathcal G}$ lies in the convex hull of the contact points. By Carath\'eodory's theorem, at most $2M+1$ of these points suffice to represent the center, yielding an achieving distribution. This establishes the asymptotic tightness of \eqref{e:ball} up to $o(A^2)$.

\noindent(3). Since the Fisher information in arc-length parameterization is $2$ regardless of the observation dimension, the proof of Corollary~\ref{cor:arc} directly establishes the asymptotic tightness of \eqref{e:arc} under uniform arc-length signaling.

\noindent(4). Write $\bm v(x)=\sqrt M x^{-2}\bm a(u(x))$. For sufficiently large $\beta$, every signal $e^{j\theta}\bm v(x)\in\mathcal S_M$ admits a phase-matched signal $e^{j\theta}\bm v(x_\beta)\in\mathcal G$ with $|x-x_\beta|\leq2\pi/\beta$. The uniform continuity of $\bm v$ ensures that the maximum displacement between the phase-matched signals vanishes as $\beta\to\infty$. Applying Lemma~\ref{lem:stability} to a capacity-achieving distribution on $\mathcal S_M$ and its phase-matched counterpart on $\mathcal G$ yields
\begin{equation*}
\liminf_{\beta\to\infty}\mathcal C_M(A,\beta)
\geq C_M(\mathcal S_M).
\end{equation*}
Together with \eqref{e:array-bound}, this establishes the rapid-winding limit.

To establish the high-SNR expansion, note that $\mathcal S_M$ is a compact smooth embedded two-dimensional surface with boundary. Regularity at broadside follows by parameterizing the curve by $u$ for positive electrical aperture, while zero electrical aperture reduces the surface to a planar annulus. Denote by $\bm J(x,\theta)$ the Fisher information matrix of the unit-amplitude channel under the parameterization $\bm g(x,\theta)=e^{j\theta}\bm v(x)$. For achievability, we have
\begin{align*}
&\liminf_{A\to\infty}\big[C_M(\mathcal S_M)-2\log_2 A\big]\\
&\!\overset{\mathrm{(a)}}{\geq}
\log_2\left(\frac{1}{2\pi e}\int_1^\tau\int_0^{2\pi}
\sqrt{\det\bm J(x,\theta)}\,\dd\theta\,\dd x\right)\\
&\!\overset{\mathrm{(b)}}{=}
\log_2\frac{\operatorname{Area}(\mathcal S_M)}{\pi e},
\end{align*}
where (a) follows from the large-sample expansion of mutual information on compact regular two-dimensional parameter domains approaching the full surface. As in the proof of Corollary~\ref{cor:arc}, the input density is proportional to the square root of the Fisher information determinant. Step (b) uses the fact that $\bm J(x,\theta)$ is twice the induced metric tensor. Using the centered array geometry, the surface area is given by
\begin{equation}
\hspace{-0.1cm}\operatorname{Area}(\mathcal S_M)
=2\pi M^2\int_1^\tau x^{-4}
\sqrt{4x^{-2}+(k\sigma_p u'(x))^2}\,\dd x.
\label{e:surface-area}
\end{equation}

For the converse, smoothly extend $\mathcal S_M$ beyond its boundary to $\mathcal S_M^\varepsilon$, with $\operatorname{Area}(\mathcal S_M^\varepsilon)\to\operatorname{Area}(\mathcal S_M)$ as $\varepsilon\to0^+$. For fixed $\varepsilon>0$, we have
\begin{align*}
C_M(\mathcal S_M)
&\!\overset{\mathrm{(a)}}{\leq}
\frac{\ln Z_1(\mathcal S_M^\varepsilon)-M\ln(\pi e)}{\ln2}\\
&\quad+\frac{1}{\ln2}\sup_{\bm g\in\mathcal S_M}
\E\operatorname{dist}^2(A\bm g+\bm n,A\mathcal S_M^\varepsilon)\\
&\!\overset{\mathrm{(b)}}{\leq}
\frac{\ln Z_1(\mathcal S_M^\varepsilon)-M\ln\pi-1}{\ln2}
+o(1)\\
&\!\overset{\mathrm{(c)}}{=}
\log_2\frac{A^2\operatorname{Area}(\mathcal S_M^\varepsilon)}
{\pi e}+o(1),
\end{align*}
where (a) follows from the information-radius bound with the auxiliary output density proportional to $\exp[-\operatorname{dist}^2(\bm y,A\mathcal S_M^\varepsilon)]$; (b) follows from the local tangent-plane approximation and Gaussian tail domination; and (c) follows from Gaussian integration over the normal space in tubular coordinates. Taking $A\to\infty$ followed by $\varepsilon\to0^+$ yields the matching upper bound, which, together with the achievability result, establishes \eqref{e:CSm}.
\end{proof}

\begin{figure}[!t]
 \centering
 \includegraphics[width=.75\linewidth]{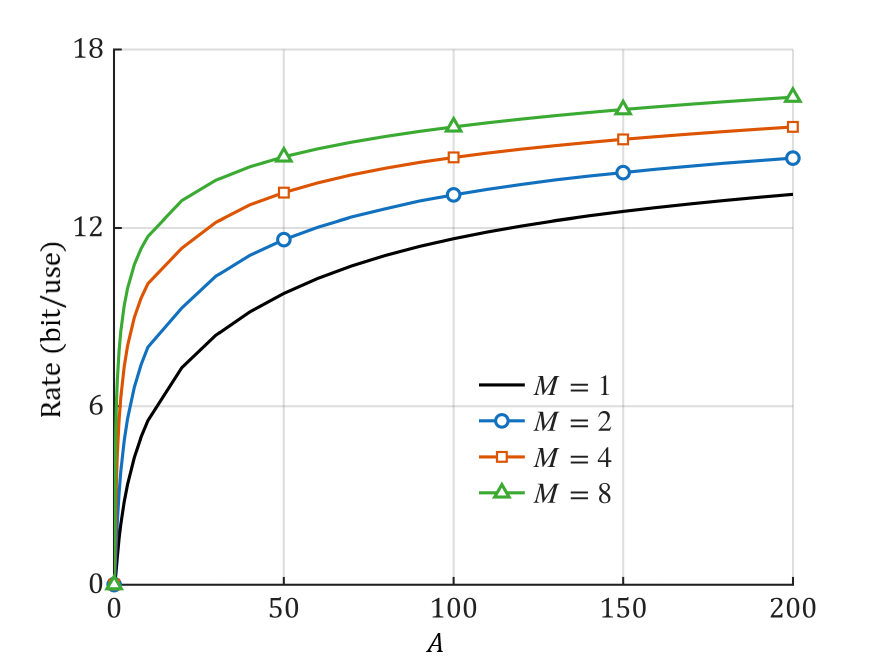}
\caption{Numerically evaluated rates for different array sizes under ideal matched transmit beamforming, with $\beta=100\pi$, $\tau=2$, and $R = D_{\min}$.}
 \label{fig:arrayrates}
\end{figure}

Fig.~\ref{fig:arrayrates} shows the numerically evaluated rates for different values of $M$. Increasing $M$ enhances both the received signal strength and the electrical aperture, thereby increasing the arc length of the signal curve. As observed in Fig.~\ref{fig:arrayrates}, larger arrays achieve higher numerical rates for the considered parameters. At the high-amplitude end of the plotted range, doubling the array size from $M=2$ to $4$ and from $M=4$ to $8$ yields a rate increase of approximately one bit per channel use. This observation is consistent with the nearly linear growth of $L_M$ with $M$ for the considered parameters and the logarithmic dependence of the high-SNR capacity on $L_M$.

\subsection{Capacity under Reduced Reception}
\label{sec:power}

While full-array observations enrich the signal geometry, optimizing the input distribution directly over the resulting signal curve can be computationally demanding. To simplify codebook design, we consider a power-only approximation (ULA-P), which replaces $\bm a(u(x))$ in \eqref{e:matched} by a fixed steering vector $\bm a(u_0)$ while preserving the signal norm. Projection onto $\bm a(u_0)/\sqrt M$ yields the sufficient scalar observation $y_{\rm P}=MAh_\beta(X)+n$, and hence
\begin{equation}
\mathcal C_M^{\mathrm P}(A,\beta)=\mathcal C_1(MA,\beta).
\label{e:power-only}
\end{equation}
This approximation enables the scalar codebook designs developed in Section~III to be reused for the array channel. We next quantify the capacity approximation error and characterize the conditions under which such a simplified design is near-optimal.

\begin{prop}[Scalar codebook reuse]
\label{prop:reuse}
Consider the power-only approximation with midpoint steering direction $u_0=(u(1)+u(\tau))/2$. Denote by $F_{\rm P}^\star$ any capacity-achieving input distribution for the scalar channel in \eqref{e:power-only}, i.e.,
\begin{equation*}
\mathcal I_{F_{\rm P}^\star}(X;y_{\rm P})
=\mathcal C_1(MA,\beta).
\end{equation*}
Reusing $F_{\rm P}^\star$ on the full-array channel in \eqref{e:matched} incurs a capacity loss bounded by
\begin{align}
&0\leq\mathcal C_M(A,\beta)-\mathcal I_{F_{\rm P}^\star}(X;\bm y)\notag\\
&\quad\leq\frac{MA\eta_u^2}{\ln2}
\big[MA+2\min\{MA,1\}\big]\notag\\
&\quad\leq\frac{3(MA\eta_u)^2}{\ln2},
\label{e:powerreuse}
\end{align}
where $\eta_u=k\sigma_p|u(\tau)-u(1)|/2$ denotes the maximum root-mean-square deviation of the unwrapped steering phases from those at $u_0$.
\end{prop}

\begin{proof}
Since $F_{\rm P}^\star$ is also a feasible input distribution for the full-array channel, the definition of capacity gives $\mathcal C_M(A,\beta)\geq\mathcal I_{F_{\rm P}^\star}(X;\bm y)$. Denote by $F_M^\star$ a capacity-achieving input distribution for the full-array channel. We have
\begin{align*}
& \mathcal C_M(A,\beta)-\mathcal I_{F_{\rm P}^\star}(X;\bm y)\\
&=\mathcal I_{F_M^\star}(X;\bm y)
-\mathcal I_{F_{\rm P}^\star}(X;\bm y)\\
&\!\overset{\mathrm{(a)}}{\leq} \mathcal I_{F_M^\star}(X;\bm y)
-\mathcal I_{F_M^\star}(X;y_{\rm P})
+\mathcal I_{F_{\rm P}^\star}(X;y_{\rm P})
-\mathcal I_{F_{\rm P}^\star}(X;\bm y)\\
&\!\overset{\mathrm{(b)}} \!{\leq} \frac{MA\eta_u^2}{\ln2}\big[MA+\min\{MA,1\}\big]
\!+\!\mathcal I_{F_{\rm P}^\star}(X;y_{\rm P})
\!-\!\mathcal I_{F_{\rm P}^\star}(X;\bm y)\\
&\!\overset{\mathrm{(c)}}{\leq}
\frac{MA\eta_u^2}{\ln2}\big[MA+2\min\{MA,1\}\big]\\
&\leq\frac{3(MA\eta_u)^2}{\ln2},
\end{align*}
where (a) follows from the optimality of $F_{\rm P}^\star$ for the power-only channel, i.e., $\mathcal I_{F_M^\star}(X;y_{\rm P})\leq\mathcal I_{F_{\rm P}^\star}(X;y_{\rm P})$.

To establish (b) and (c), decompose $\bm y$ into its scalar projection $y_\parallel=\bm a^H(u_0)\bm y/\sqrt M$ and the observations $\bm y_\perp$ in the orthogonal complement. The conditional mean of $y_\parallel$ is $MAh_\beta(x)b(u(x))$, where $b(u)=M^{-1}\sum_{m=0}^{M-1}\cos(kp_m(u-u_0))$ by the symmetry of the centered array. Since $|b(u)|\leq1$ and $0\leq1-b(u)\leq(k\sigma_p)^2(u-u_0)^2/2\leq\eta_u^2/2$, the conditional means of $y_\parallel$ and $y_{\rm P}$ have magnitudes bounded by $MA$ and differ by at most $MA\eta_u^2/2$. Lemma~\ref{lem:stability} therefore gives, for any input distribution $F$,
\begin{equation*}
\left|\mathcal I_F(X;y_\parallel)-\mathcal I_F(X;y_{\rm P})\right|
\leq\frac{MA\eta_u^2}{\ln2}\min\{MA,1\}.
\end{equation*}

For (b), the conditional mean of $\bm y_\perp$ has squared norm $(MA)^2|h_\beta(x)|^2[1-b^2(u(x))]\leq(MA\eta_u)^2$. By the mutual information chain rule, conditional independence of $y_\parallel$ and $\bm y_\perp$ given $X$, and the information-radius bound with the noise distribution as the reference output distribution,
\begin{align*}
\mathcal I_F(X;\bm y)-\mathcal I_F(X;y_\parallel)
&=\mathcal I_F(X;\bm y_\perp|y_\parallel)\\
&\leq\mathcal I_F(X;\bm y_\perp)
\leq\frac{(MA\eta_u)^2}{\ln2}.
\end{align*}
Combining this inequality with the scalar mutual information bound for $F=F_M^\star$ establishes (b).

For (c), the data processing inequality gives
\begin{align*}
\mathcal I_{F_{\rm P}^\star}(X;y_{\rm P})
-\mathcal I_{F_{\rm P}^\star}(X;\bm y)
&\leq\mathcal I_{F_{\rm P}^\star}(X;y_{\rm P})
-\mathcal I_{F_{\rm P}^\star}(X;y_\parallel)\\
&\leq\frac{MA\eta_u^2}{\ln2}\min\{MA,1\}.
\end{align*}
This establishes (c) and completes the proof of \eqref{e:powerreuse}.
\end{proof}

Proposition~\ref{prop:reuse} identifies $MA\eta_u$ as the key parameter governing the performance guarantee of scalar codebook reuse. For fixed $A$ and $kd$, the loss bound scales as $\mathcal O(M^4\Delta u^2)$, where $\Delta u=|u(\tau)-u(1)|$. Thus, scalar codebooks are particularly suitable for arrays with small electrical apertures or narrow feasible direction spans.
\section{From Signal Space to Physical State Space}
\label{sec:physical}

Having characterized capacity and optimal input distributions in the signal space, we now examine their implications for physical-state distributions, motion geometry, and position quantization.

The Karush-Kuhn-Tucker (KKT) conditions characterize capacity-achieving input distributions and provide a basis for assessing the optimality of numerically computed codebooks~\cite{dytso2019mimo}. For a candidate signal distribution $F_G$ with induced output density $p_{F_G}$, the KKT residual is defined as
\begin{equation}
K_{F_G}(\bm g)
=\frac{D(p(\cdot|\bm g)\Vert p_{F_G})}{\ln2}
-\mathcal I_{F_G}(G;\bm y),
\label{e:kkt-residual}
\end{equation}
where $p(\cdot|\bm g)$ denotes the conditional output density. For a capacity-achieving distribution, the residual is zero on its support and nonpositive throughout the feasible signal set. More generally, the capacity shortfall satisfies
\begin{equation}
0\leq C_M(\mathcal G)-\mathcal I_{F_G}(G;\bm y)
\leq\max_{\bm g\in\mathcal G}K_{F_G}(\bm g).
\label{e:kkt-gap}
\end{equation}
In the following numerical examples, we optimize discrete input distributions, compute their mutual information to obtain achievable rates, and assess their optimality using numerically evaluated KKT residuals.

\subsection{Optimal Physical-State Distributions}
\label{sec:physical-distribution}

Sections~\ref{sec:scalar} and \ref{sec:array} characterize the capacity-achieving signal distributions under scalar and array observations. To translate these results into implementable physical signaling strategies, we further examine how the optimal signal distributions are realized through the agent's physical states.

\begin{prop}[Optimal physical-state distributions]
\label{prop:physical-lift} ~

\begin{enumerate}[label=\textup{(\arabic*)},leftmargin=*,itemsep=.25em]
\item \emph{One-to-one mapping:} For scalar or array observations on a one-sided track, a capacity-achieving range distribution $F^\star$ uniquely determines its physical realization. Each mass point at $x$ transfers its probability to the unique feasible inverse position
\begin{equation}
q_\pm(x)=\pm\sqrt{D_{\min}^2x^2-R^2}.
\end{equation}
For a range distribution admitting a density $f_X^\star$, the corresponding physical-state density is
\begin{equation}
f_Q^\star(q)
=\frac{|q|}{D_{\min}\sqrt{R^2+q^2}}
f_X^\star\left(\frac{\sqrt{R^2+q^2}}{D_{\min}}\right).
\label{e:physical-density}
\end{equation}

\item \emph{Many-to-one mapping:} For any sensing map, the probability associated with each signal can be arbitrarily distributed among its feasible physical-state preimages. Given a capacity-achieving signal distribution $F_G^\star$, every physical-state distribution of the form
\begin{equation}
F_Q^\star(\mathcal B)
=\int_{\mathcal G}
F_{Q|G}(\mathcal B|\bm g)\,\dd F_G^\star(\bm g)
\label{e:physical-lift}
\end{equation}
achieves capacity, where $\mathcal B$ is any Borel subset of $\mathcal Q$ and $F_{Q|G}(\cdot|\bm g)$ is any measurable conditional distribution supported on the feasible physical states inducing $\bm g$.
\end{enumerate}
\end{prop}

\begin{proof}
Since $Q\to G\to\bm y$ forms a Markov chain with $G$ determined by $Q$, we have $\mathcal I(Q;\bm y)=\mathcal I(G;\bm y)$. For (1), \eqref{e:physical-density} follows from the change of variables with $|x'(q)|=|q|/(D_{\min}\sqrt{R^2+q^2})$. For (2), every physical-state distribution in \eqref{e:physical-lift} induces the same capacity-achieving signal distribution $F_G^\star$ and hence achieves capacity.
\end{proof}

\begin{figure*}[!t]
    \centering
    \begin{minipage}[t]{0.43\textwidth}
        \vspace{0pt}
        \centering
        \subfloat[]{%
            \includegraphics[width=\linewidth]{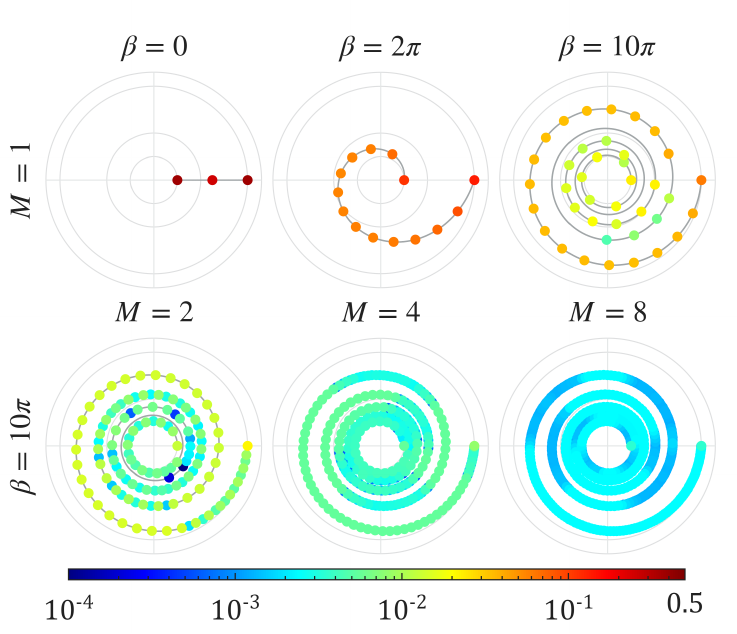}
            \label{fig:position_codebooks_echo}
        }
    \end{minipage}
    \begin{minipage}[t]{0.45\textwidth}
        \vspace{0pt}
        \centering
        \setlength{\parskip}{0pt}
        \subfloat[$\beta=10\pi$, $M=1$]{%
            \includegraphics[width=\linewidth]{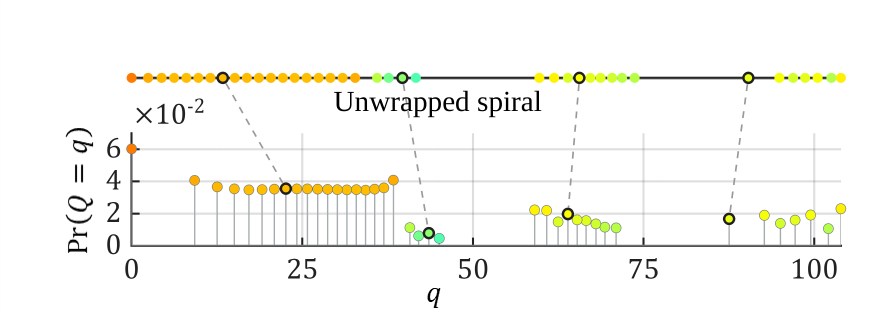}
            \label{fig:position_codebooks_M1}
        }
        \par\nointerlineskip
        \subfloat[$\beta=10\pi$, $M=8$]{%
            \includegraphics[width=\linewidth]{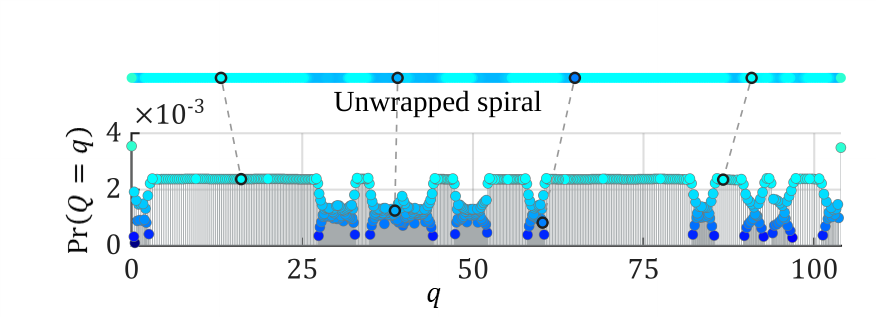}
            \label{fig:position_codebooks_M8}
        }
    \end{minipage}
    \caption{Numerically optimized codebooks and their physical 
    realizations for $A=5$, $\tau=2$, and 
    $R = D_{\min}=60\,\mathrm{m}$.
    (a) Normalized echo constellations for $M=1$ with 
    $\beta\in\{0,2\pi,10\pi\}$ and for $\beta=10\pi$ 
    with $M\in\{2,4,8\}$.
    (b) and (c) Arc-length representations and corresponding 
    physical-position probability masses.}
    \label{fig:position_codebooks}
\end{figure*}

The physical realization of an optimal range distribution depends on the observation model when the inverse range mapping is not unique.
\begin{itemize}[leftmargin=0.5cm]
\item \emph{Scalar observations:} By Proposition~\ref{prop:physical-lift}, the probability associated with each range can be arbitrarily distributed between its feasible inverse positions.
\item \emph{Array observations:} For $M\geq2$, the relative receive phases distinguish positions on opposite sides of broadside at the same range. Their probability allocation therefore needs to be jointly optimized.
\end{itemize}

To examine how directional information shapes the optimal physical-state distribution, we apply \eqref{e:physical-density} to the high-SNR arc-length law. On a one-sided parallel track, this gives
\begin{equation}
\hspace{-0.3cm}f_Q^{\rm arc}(q)
\!=\!\frac{M}{L_MD_{\min}x^3}
\sqrt{(4+\beta^2x^2)u^2
+(k\sigma_p)^2(1-u^2)^2},
\label{e:array-position-density}
\end{equation}
where $x=x(q)$ and $u=u(q)$. At broadside, $f_Q^{\rm arc}(0)=Mk\sigma_p/(RL_M)$, which vanishes for scalar observations but remains positive for a nonzero electrical aperture. This reflects the second-order variation in range and the first-order variation in direction near broadside.

\begin{figure}[!t]
 \centering
 \subfloat[]{\includegraphics[width=.35\linewidth]{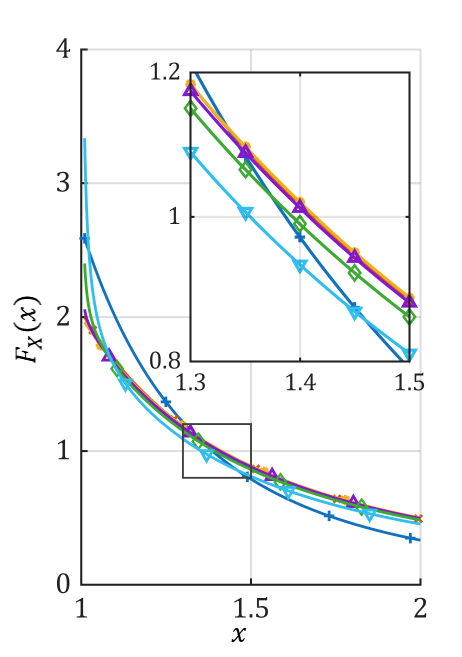}\label{fig:scalar-x}}
 \subfloat[]{\includegraphics[width=.35\linewidth]{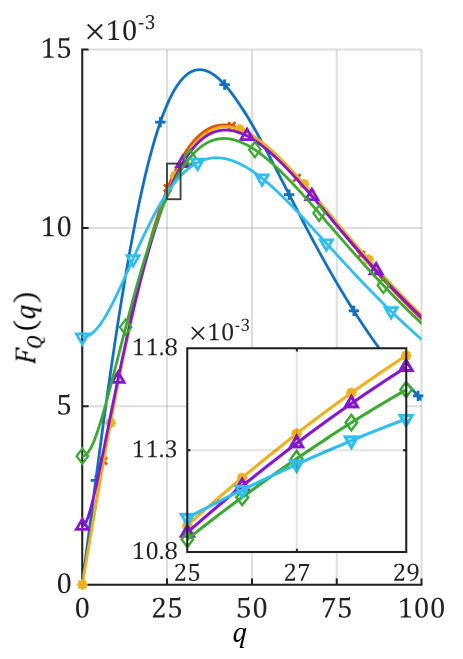}\label{fig:scalar-q}}
 \includegraphics[width=.2\linewidth]{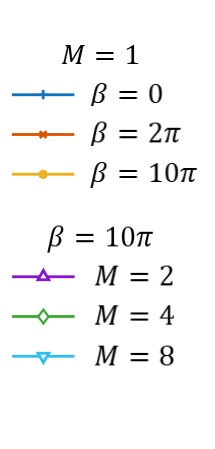}
 \caption{High-SNR arc-length densities in (a) normalized range $x$ and (b) physical position $q$ for different winding rates $\beta$ and array sizes $M$, with $R = D_{\min}=60$ m and $\tau=2$.}
 \label{fig:distribution}
\end{figure}

To illustrate how signal geometry shapes the distribution of physical states, we examine both finite-SNR codebooks and their high-SNR limiting distributions on the positive branch of the track. For $A=5$, Fig.~\ref{fig:position_codebooks} shows the discrete codebooks obtained through KKT-residual-based optimization and their corresponding realizations in physical space. For the same range and array parameters, Fig.~\ref{fig:distribution} presents the high-SNR arc-length densities $f_X^{\rm arc}(x)$ and $f_Q^{\rm arc}(q)$ in the normalized range and physical position domains, respectively. Together, these results illustrate how the winding rate and array size shape the information-bearing physical states at finite SNR and in the high-SNR limit. For a symmetric two-sided track in the scalar case, positions $q$ and $-q$ induce identical signal points, allowing the probability mass at each range to be split arbitrarily between the two branches without affecting capacity. We therefore omit further discussion of this case.

The finite-SNR codebooks in Fig.~\ref{fig:position_codebooks} reveal how the geometry of the sensing map governs the selection of discrete physical states and their probabilities.
\begin{itemize}[leftmargin=0.5cm]
    \item For $M=1$, increasing $\beta$ enriches the constellation from a few amplitude levels to a larger set of signal points along the InSS. The additional phase variation improves signal distinguishability, enabling more physical states to carry information.
    \item For fixed $\beta=10\pi$, increasing $M$ substantially increases the number of support points while reducing their individual probability masses. The combined power gain and directional sensitivity of the array allow finer discrimination between physical states.
    \item As shown in Figs.~\ref{fig:position_codebooks_M1} and \ref{fig:position_codebooks_M8}, the optimized constellations induce nonuniformly spaced physical positions with unequal probability masses. For $M=1$, the support points exhibit pronounced clustering and gaps along the track, whereas increasing $M$ leads to a denser and more evenly distributed set of support points. Moreover, as implied by the contact geometry in Theorem~\ref{thm:binary}, capacity-achieving physical signaling need not span the entire feasible track.
\end{itemize}

The high-SNR arc-length laws in Fig.~\ref{fig:distribution} provide a complementary characterization of the optimal physical-state distributions in the asymptotic regime. The following observations can be made.
\begin{itemize}[leftmargin=0.5cm]
    \item The continuous arc-length laws more clearly reveal the effect of the nonlinear mapping between normalized range and physical position. While $f_X^{\rm arc}(x)$ decreases monotonically with $x$, $f_Q^{\rm arc}(q)$ exhibits an interior peak for the parameters considered, reflecting the interplay between increasing range sensitivity to physical displacement and decreasing echo sensitivity to range.
    \item For $M=1$, increasing $\beta$ shifts probability mass toward larger ranges, with $f_X^{\rm arc}(x)$ approaching a density proportional to $x^{-2}$ and the peak of $f_Q^{\rm arc}(q)$ moving away from broadside. The near coincidence of the curves for $\beta=2\pi$ and $\beta=10\pi$ indicates that the arc-length law becomes largely insensitive to $\beta$ once phase variation dominates the arc-length element.
    \item For fixed $\beta=10\pi$, increasing $M$ shifts probability mass toward broadside. Unlike the scalar density, which vanishes at $q=0$, the array-induced physical position density is positive at broadside and increases there with $M$ for the array sizes considered. This difference stems from the first-order directional sensitivity of the array response at broadside, where the range-dependent amplitude and propagation phase are locally stationary.
\end{itemize}

\begin{rem}
Moderate winding rates are used in the numerical examples to facilitate visualization of the signal geometry and codebook structure. These examples are based on the idealized plane-wave channel, while physical deployments require the far-field conditions specified in Section~\ref{sec:model}.
\end{rem}

\subsection{Capacity under Physical-State Constraints}
\label{sec:motion-geometry}

As established by Proposition~\ref{prop:physical-lift} and illustrated by the preceding results, optimal physical signaling is governed by the geometry of the induced signal set. We next investigate how extending the motion domain from a linear track to a planar or spatial region affects the signal geometry and the resulting channel capacity.

Extending the physical state space in Section~\ref{sec:channel} to two or three dimensions, denote the agent's position by $\bm q=(q_1,q_2)^\top$ or $\bm q=(q_1,q_2,q_3)^\top$, with the first coordinate along the array axis. The range and direction cosine are given by
\begin{equation}
D(\bm q)=\|\bm q\|,\quad
u(\bm q)=\frac{q_1}{D(\bm q)}.
\end{equation}
With the same normalization as in Section~\ref{sec:channel}, $x(\bm q)=D(\bm q)/D_{\min}$, the scalar and matched-array signals become $h_\beta(x(\bm q))$ and $\sqrt M h_\beta(x(\bm q))\bm a(u(\bm q))$, respectively.

\begin{prop}[Capacity equivalence]
\label{prop:motion-equivalence}
Consider two nonempty compact physical domains $\mathcal Q_1$ and $\mathcal Q_2$ with identical channel parameters and positive minimum ranges. The following results hold.
\begin{enumerate}[label=\textup{(\arabic*)},leftmargin=*,itemsep=.25em]
\item \emph{Scalar observations:} The two domains have the same capacity whenever their attainable range sets coincide, i.e.,
\begin{equation}
x(\mathcal Q_1)=x(\mathcal Q_2).
\label{e:scalar-equivalence}
\end{equation}
\item \emph{Array observations:} Under the matched-array model, the two domains have the same capacity whenever their attainable range-direction sets coincide, i.e.,
\begin{equation}
\hspace{-0.3cm}\{(x(\bm q),u(\bm q)):\bm q\in\mathcal Q_1\}
=\{(x(\bm q),u(\bm q)):\bm q\in\mathcal Q_2\}.
\label{e:array-equivalence}
\end{equation}
\end{enumerate}
\end{prop}

\begin{proof}
For scalar observations, the normalized range $x$ uniquely determines the signal $h_\beta(x)$, whereas for matched-array observations, the pair $(x,u)$ uniquely determines the signal $\sqrt M h_\beta(x)\bm a(u)$. Thus, \eqref{e:scalar-equivalence} and \eqref{e:array-equivalence} ensure identical signal sets under the respective observation models.
\end{proof}

\begin{figure}[!t]
    \centering
    \begin{subfigure}[t]{0.49\linewidth}
        \centering
        \includegraphics[width=\linewidth]{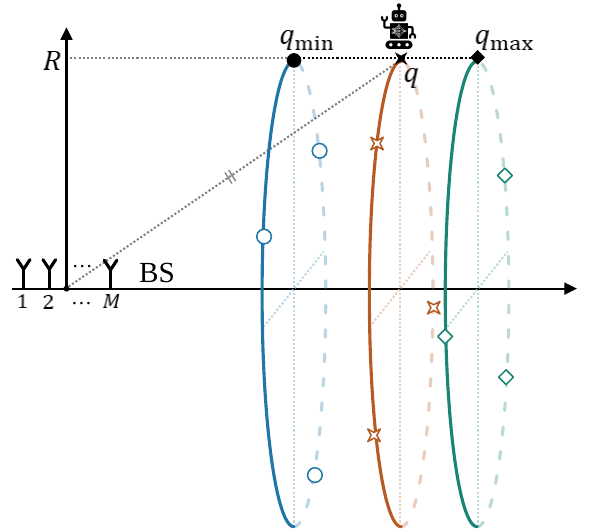}
        \caption{$M=1$}
        \label{fig:motion-equivalence-scalar}
    \end{subfigure}
    \begin{subfigure}[t]{0.49\linewidth}
        \centering
        \includegraphics[width=\linewidth]{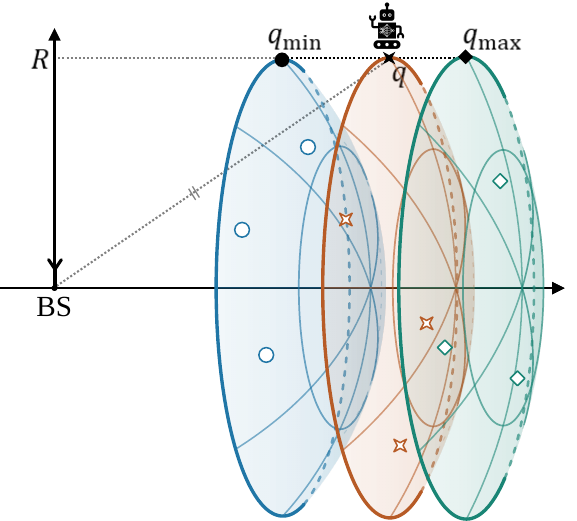}
        \caption{$M\geq 2$}
        \label{fig:motion-equivalence-array}
    \end{subfigure}
    \caption{Equivalent physical positions under scalar and ULA observations: (a) a sphere centered at the BS with constant range; (b) a circle perpendicular to the array axis with constant range and direction cosine.}
    \label{fig:motion-equivalence}
\end{figure}

To clarify when additional motion freedom translates into communication gains, Fig.~\ref{fig:motion-equivalence} illustrates the physical positions that induce identical signals under scalar and ULA observations. Together with Proposition~\ref{prop:motion-equivalence}, it shows that additional physical freedom enriches the attainable signal set through spatial variations resolved by the BS. Under scalar observations, extending motion to three dimensions leaves the inverse-square spiral unchanged when the attainable range set is preserved, so the capacity analysis in Section~\ref{sec:scalar} remains applicable. A ULA with nonzero electrical aperture additionally responds to direction, allowing independent range and directional variations to generate a two-dimensional surface of InSS curves. This directional sensitivity also explains the gains beyond array power amplification quantified in Section~\ref{sec:array}, even along a one-dimensional track where the signal set remains a curve. The proposed geometric framework thus connects physical motion to its information-bearing effect and suggests jointly designing the array's electrical aperture and orientation with the agent's motion geometry.

The preceding analysis assumes that the agent can select any feasible physical state. In practice, physical signaling may be restricted to a finite collection of positions. We now quantify the resulting capacity loss on a one-dimensional track and establish the spatial resolution required to retain the capacity of continuous-position signaling.

Consider a position quantizer $P:\mathcal Q\to\mathcal Q_{\rm d}$ on a one-dimensional track, where $\mathcal Q_{\rm d}=P(\mathcal Q)\subseteq\mathcal Q$ is a finite set of feasible positions. The quantized input $\widehat Q=P(Q)$ induces the signal set $\mathcal G_{\rm d}=\bm\mu_Q(\mathcal Q_{\rm d})$, with the original channel normalization unchanged. The maximum quantization errors in the physical and signal spaces are given by
\begin{align}
d_P&=\sup_{q\in\mathcal Q}|q-P(q)|,\\
\varepsilon_{\max}
&=\sup_{q\in\mathcal Q}
\|\bm\mu_Q(q)-\bm\mu_Q(P(q))\|.
\end{align}

\begin{prop}[Capacity loss due to position quantization]
\label{prop:quantization}
Restricting the feasible position set from $\mathcal Q$ to $\mathcal Q_{\rm d}$ incurs a capacity loss bounded by
\begin{equation}
0\leq C_M(\mathcal G)-C_M(\mathcal G_{\rm d})
\leq\frac{2A\varepsilon_{\max}}{\ln2}
\min\{Ar_{\mathcal G},\sqrt M\}.
\label{e:quantization-loss}
\end{equation}
\end{prop}

\begin{proof}
Since $\mathcal G_{\rm d}\subseteq\mathcal G$, signal set inclusion establishes the lower bound in \eqref{e:quantization-loss}. The sensing maps $\bm\mu_Q$ and $\bm\mu_Q\circ P$ have a common minimum enclosing ball of radius $r_{\mathcal G}$ and a maximum signal displacement of $\varepsilon_{\max}$. Lemma~\ref{lem:stability} therefore establishes the upper bound.
\end{proof}

\begin{figure}[!t]
    \centering
    \subfloat[]{\includegraphics[width=.35\linewidth]{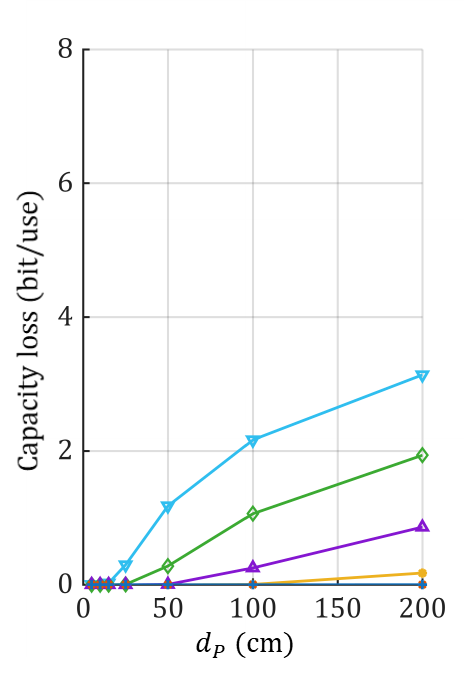}\label{fig:quantization-A5}}
    \subfloat[]{\includegraphics[width=.35\linewidth]{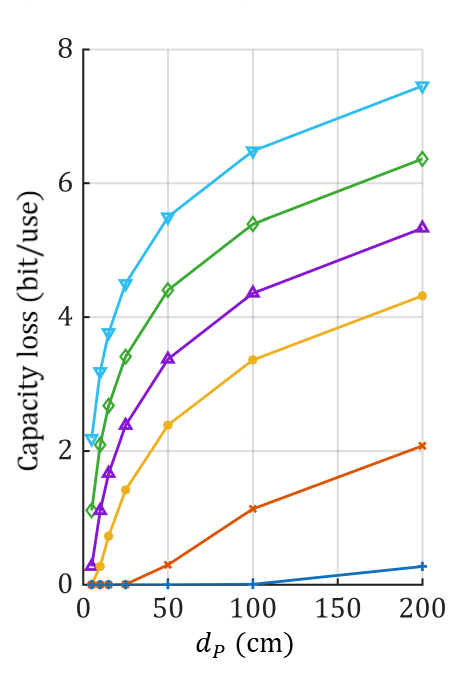}\label{fig:quantization-A100}}
    \includegraphics[width=.2\linewidth]{fig/distribution_legend.pdf}
    \caption{Capacity loss due to uniform physical position quantization versus the maximum position quantization error $d_P$ for (a) $A=5$ and (b) $A=100$, with $R = D_{\min}=60$ m and $\tau=2$.}
    \label{fig:position-quantization}
\end{figure}

Quantization of physical states induces signal-space perturbations whose magnitude depends on the geometry of the sensing map. Proposition~\ref{prop:quantization} relates these perturbations to the resulting capacity loss, thereby linking physical position resolution to information-theoretic performance. To illustrate this relationship, Fig.~\ref{fig:position-quantization} depicts the capacity loss as a function of the maximum physical position quantization error $d_P$ for different channel configurations. The positions are uniformly quantized with spacing $2d_P$, and the input probabilities are numerically optimized over the resulting discrete position set. The numerical results yield the following observations.
\begin{itemize}
    \item For scalar observations, the capacity loss becomes more pronounced as $\beta$ increases. This is because a larger winding rate induces more rapid phase variations with physical position, resulting in larger signal-space perturbations for a given physical quantization error.
    \item For a fixed winding rate, the capacity loss increases with the array size. Both the increased array gain and the enhanced directional discrimination contribute to the sensitivity of the received signal to position quantization. Consequently, finer physical position resolution is required to fully exploit the capacity gains afforded by larger arrays.
    \item Comparing Figs.~\ref{fig:position-quantization}(a) and (b), the capacity loss is substantially greater at larger $A$. Unlike $\beta$ and $M$, increasing $A$ does not alter the normalized signal geometry but amplifies the quantization-induced signal perturbation relative to the noise level. Moreover, while the continuous-position capacity grows with $A$, the capacity under a fixed position quantizer remains bounded by the logarithm of the number of available positions.
\end{itemize}
These observations highlight the interplay between physical position resolution and signal-space resolution, with the latter governed by the signal geometry and the noise scale. In particular, finer physical position resolution is required to fully realize the capacity gains enabled by improved signal-space resolution.

\section{Conclusion}
\label{sec:conclusion}
Embodied communication opens up a new avenue for information exchange by making an agent's physical states a communication resource. 
This work has characterized the fundamental information-bearing capability of this resource under coherent sensing. 
The results delineate the regimes in which intrinsic physical coupling limits communication capacity and those in which its information-theoretic effect becomes negligible. 
They further distinguish between physical degrees of freedom that enrich the attainable signal set and those that merely provide alternative realizations of the same signals. 
Overall, these findings establish how the communication potential of physical states depends on the interplay between propagation physics, sensing capabilities, and physical-state control, providing fundamental benchmarks for assessing and exploiting this new communication resource.

Beyond embodied communication, this work offers broader insights into Gaussian channels with evolving signal geometries. 
In particular, geometric convergence of signal sets and asymptotic equivalence in capacity are distinct notions when the observation resolution improves simultaneously. 
Even signal sets approaching the same limiting region with identical capacity pre-logs can exhibit an unbounded capacity gap. 
Moreover, the critical-scale analysis reveals that capacity depends not only on the extent of geometric coverage but also on how this coverage is distributed locally, as exemplified by generalized spirals with identical radial extent and total phase span but different winding profiles. 
By transforming the fine-scale structure of the signal set into a limiting probability distribution through an area-preserving transformation, this work demonstrates how entropy can provide a quantitative link between evolving signal geometry and capacity beyond conventional dimensional and volumetric characterizations.

\appendices
\section{Proof of \eqref{e:entropy-sup}}\label{app:critical-entropy}
This appendix provides the technical details of the upper- and lower-bound arguments used to establish \eqref{e:entropy-sup} in the proof of Theorem~\ref{thm:critical}. Throughout, let $A\to\infty$ with $\beta/A\to c$, and let $V$ be defined in \eqref{e:phase-correction}.

\subsection{Upper Bound}

Consider any subsequence along which $X\Rightarrow X_\infty\sim F_\infty$. Writing $F_W$ for the law of a random variable $W$, with the convention $\mathcal H(W)=-\infty$ for non-absolutely continuous laws, we have
\begin{align}
\limsup_{A\to\infty}\mathcal H(V)
&=\limsup_{A\to\infty}\left\{\ln\pi+\E|V|^2-D(F_V\Vert F_n)\right\}\notag\\
&=\limsup_{A\to\infty}\left\{\ln\pi+\E[X^{-4}]+A^{-2}-D(F_V\Vert F_n)\right\}\notag\\
&\!\overset{(a)}{=}\ln\pi+\lim_{A\to\infty}\E[X^{-4}]
-\liminf_{A\to\infty}D(F_V\Vert F_n)\notag\\
&=\ln\pi+\int_{\mathcal X}x^{-4}\,\dd F_\infty(x)
-\liminf_{A\to\infty}D(F_V\Vert F_n)\notag\\
&\!\overset{(b)}{=}\ln\pi+\E|V_\infty|^2
-\liminf_{A\to\infty}D(F_V\Vert F_n)\notag\\
&\!\overset{(c)}{\leq}\ln\pi+\E|V_\infty|^2-D(F_{V_\infty}\Vert F_n)\notag\\
&=\mathcal H(V_\infty),
\label{e:entropy-upper-semicontinuity}
\end{align}
where (a) follows from weak convergence and the boundedness and continuity of $x^{-4}$ on $\mathcal X$, (b) follows from $|V_\infty|=X_\infty^{-2}$, and (c) follows from $V\Rightarrow V_\infty$ and the lower semicontinuity of relative entropy \cite{vanerven2014renyi}. 

We then establish the limiting observation $V_\infty$ below. Recall that $\widehat X=(|y_\beta|/A)^{-1/2}$ and note that, by circular symmetry, $n_V\triangleq\Re(ne^{j\beta X})\sim\mathcal N(0,1/2)$ is independent of $X$. A Taylor expansion of $\widehat X$ then yields
\begin{equation}\label{e:x_hat}
\widehat X
=\left|X^{-2}+\frac{ne^{j\beta X}}{A}\right|^{-1/2}
=X-\frac{X^3n_V}{2A}+O_{\mathbb P}(A^{-2}),
\end{equation}
uniformly over $X\in\mathcal X$. Substituting into \eqref{e:phase-correction} yields
\begin{align}
V
&=\left(X^{-2}+\frac{ne^{j\beta X}}{A}\right)e^{j\beta(\widehat X-X)}\notag\\
&\!\overset{(a)}{=}\left(X^{-2}+\frac{ne^{j\beta X}}{A}\right)
\exp\left(-j\frac{\beta X^3n_V}{2A}+O_{\mathbb P}(A^{-1})\right)\notag\\
&=X^{-2}\exp\left(-j\frac{\beta X^3n_V}{2A}\right)+O_{\mathbb P}(A^{-1})\notag\\
&\!\overset{(b)}{\Rightarrow} X_\infty^{-2}\exp\left(-j\frac{cX_\infty^3n_V}{2}\right)\notag\\
&\triangleq V_\infty,
\label{e:critical-weak-limit}
\end{align}
where (a) follows from \eqref{e:x_hat} and $\beta=O(A)$, while (b) follows from $\beta/A\to c$, the independence of $n_V$ and $X$, the continuous mapping theorem, and Slutsky's theorem. Conditional on $X_\infty=x$, the phase of $V_\infty$ has the wrapped Gaussian density $p_c(\eta\mid x)$ defining $\mathcal H_c(x)$.

\subsection{Lower Bound}

To establish (a) of \eqref{e:critical-entropy-lower}, we strengthen the weak convergence of $V$ to $V_\infty$ established above to differential entropy convergence, namely, $\mathcal H(V)\to\mathcal H(V_\infty)$ for any fixed continuous input density $f_X$ on $\mathcal X$. The proof proceeds in three steps:
\begin{itemize}[leftmargin = 0.5cm]
    \item Deriving an output density representation suitable for asymptotic analysis through phase-period partitioning followed by local rescaling;
    \item Establishing almost-everywhere convergence of the output density by analyzing the pointwise limit of the transformed integrands, with an integrable majorant justifying the interchange of the limit with summation and integration;
    \item Establishing differential entropy convergence via dominated convergence upon constructing an integrable majorant for the entropy integrand.
\end{itemize}

\noindent\emph{(i) Output density representation:} To facilitate the subsequent asymptotic analysis, we introduce the scaled squared distance appearing in the Gaussian exponent,
\begin{equation*}
\Gamma_A(x,\widehat x,t)\triangleq A^2|x^{-2}-\widehat x^{-2}e^{jt}|^2.
\end{equation*}
For a given output point $\widehat x^{-2}e^{j\eta}$ with $\widehat x>0$ and $\eta\in[-\pi,\pi)$, we partition the input interval into phase periods, within each of which the phase residual is rescaled according to
\begin{align*}
v&=A[\eta+\beta(x-\widehat x)-2\pi k],\\
x&=\widehat x+\frac{2\pi k-\eta+v/A}{\beta},\\
\dd x&=\frac{\dd v}{A\beta},
\end{align*}
where $k\in\mathbb Z$ indexes the phase periods. For fixed $\widehat x$ and $\eta$, the resulting integration domain for the $k$th period is
\begin{equation*}
\mathcal D_{k,A}\triangleq
\left\{v\in[-\pi A,\pi A):
\widehat x+\frac{2\pi k-\eta+v/A}{\beta}\in\mathcal X
\right\}.
\end{equation*}
Under this parametrization, the output density becomes
\begin{align}
&p_V(\widehat x^{-2}e^{j\eta})\notag\\
&\!\overset{(a)}{=}\frac{A^2}{\pi}\int_1^\tau f_X(x)
e^{-\Gamma_A(x,\widehat x,\eta+\beta(x-\widehat x))}\,\dd x\notag\\
&\!\overset{(b)}{=}\frac{A}{\pi\beta}\sum_{k\in\mathbb Z}
\int_{\mathcal D_{k,A}}f_X(x)e^{-\Gamma_A(x,\widehat x,v/A)}\,\dd v,
\label{e:critical-density-transform}
\end{align}
where (a) follows from the conditional Gaussian density under the area-preserving phase correction, whereas (b) uses the above change of variables together with the $2\pi$-periodicity of $\Gamma_A$ in its third argument. Hereafter, $x$ in the transformed integrals is understood as a function of $k$ and $v$.

\noindent\emph{(ii) Almost-everywhere density convergence:} To evaluate the limit of \eqref{e:critical-density-transform}, we first characterize the pointwise limit of the transformed integrands. For fixed $k$, $v$, $\eta$, and $\widehat x\in(1,\tau)$, the above change of variables gives $x\to\widehat x$, with $v\in\mathcal D_{k,A}$ for sufficiently large $A$. Since $\beta/A\to c$, Taylor expansions yield
\begin{align*}
A(x^{-2}-\widehat x^{-2})
&\to-\frac{2\widehat x^{-3}(2\pi k-\eta)}{c},\\
2A^2(x\widehat x)^{-2}[1-\cos(v/A)]
&\to\widehat x^{-4}v^2.
\end{align*}
To justify passing the limit through the summation and integration, we establish a uniform lower bound on $\Gamma_A$. Specifically, for $\widehat x\in[1/2,2\tau]$ and $v\in\mathcal D_{k,A}$,
\begin{align}
\Gamma_A(x,\widehat x,v/A)
&=A^2(x^{-2}-\widehat x^{-2})^2\notag\\
&\quad+2A^2(x\widehat x)^{-2}[1-\cos(v/A)]\notag\\
&\!\overset{(a)}{\geq}\frac{4A^2}{(2\tau)^6}|x-\widehat x|^2
+\frac{4(x\widehat x)^{-2}v^2}{\pi^2}\notag\\
&\geq\frac{4A^2}{(2\tau)^6}|x-\widehat x|^2
+\frac{v^2}{\pi^2\tau^4}\notag\\
&=\frac{4A^2}{(2\tau)^6\beta^2}|2\pi k-\eta+v/A|^2
+\frac{v^2}{\pi^2\tau^4}\notag\\
&\geq\frac{16\pi^2A^2}{(2\tau)^6\beta^2}
[(|k|-1)^+]^2+\frac{v^2}{\pi^2\tau^4}\notag\\
&\!\overset{(b)}{\geq}\kappa(k^2+v^2)-C,
\label{e:critical-exponent-bound}
\end{align}
where (a) follows from the mean value theorem together with $1-\cos t\geq2t^2/\pi^2$ for $|t|\leq\pi$, while (b) follows from $A/\beta\to1/c$, with constants $C,\kappa>0$ independent of $A$, $k$, $v$, $\widehat x$, and $\eta$ for sufficiently large $A$. By boundedness of $f_X$, the transformed integrands, extended by zero outside $\mathcal D_{k,A}$, admit the common majorant $\|f_X\|_\infty e^C e^{-\kappa(k^2+v^2)}$, which is integrable over $\mathbb Z\times\R$.

Combining the pointwise limits with the above majorant, we obtain for $\widehat x\in(1,\tau)$
\begin{align}
&\lim_{A\to\infty}p_V(\widehat x^{-2}e^{j\eta})\notag\\
&=\frac{1}{\pi c}\lim_{A\to\infty}
\sum_{k\in\mathbb Z}\int_{\mathcal D_{k,A}}
f_X(x)e^{-\Gamma_A(x,\widehat x,v/A)}\,\dd v\notag\\
&\!\overset{(a)}{=}\frac{1}{\pi c}\sum_{k\in\mathbb Z}\int_{\R}
\lim_{A\to\infty}
\left[f_X(x)e^{-\Gamma_A(x,\widehat x,v/A)}
\mathbf{1}_{\mathcal D_{k,A}}(v)\right]\dd v\notag\\
&\!\overset{(b)}{=}\frac{f_X(\widehat x)}{\pi c}
\sum_{k\in\mathbb Z}\int_{\R}
\exp\left[-\frac{4(2\pi k-\eta)^2}{c^2\widehat x^6}
-\widehat x^{-4}v^2\right]\dd v\notag\\
&\!\overset{(c)}{=}\frac{f_X(\widehat x)\widehat x^2}{\sqrt{\pi}c}
\sum_{k\in\mathbb Z}
\exp\left[-\frac{4(2\pi k-\eta)^2}{c^2\widehat x^6}\right]\notag\\
&=\frac{f_X(\widehat x)p_c(\eta\mid\widehat x)}{2\widehat x^{-5}}\notag\\
&=p_{V_\infty}(\widehat x^{-2}e^{j\eta}),
\label{e:critical-density-limit}
\end{align}
where (a) follows from dominated convergence, (b) evaluates the pointwise limit using the preceding Taylor expansions together with continuity of $f_X$, and (c) follows from Gaussian integration. The final two equalities follow, respectively, from the wrapped Gaussian density and the change of variables $(x,\eta)\mapsto x^{-2}e^{j\eta}$ with absolute Jacobian determinant $2x^{-5}$.

It remains to establish density convergence outside $\mathcal G_\infty$. Denoting the radial distance to $\mathcal G_\infty$ by $d(z)\triangleq\operatorname{dist}(|z|,[\tau^{-2},1])$, we obtain from the conditional Gaussian density under the area-preserving phase correction
\begin{equation}
p_V(z)\leq\frac{A^2}{\pi}e^{-A^2d(z)^2},
\label{e:critical-density-tail}
\end{equation}
which implies $p_V(z)\to0$ outside $\mathcal G_\infty$. Since $V_\infty$ is supported on $\mathcal G_\infty$, this result, combined with \eqref{e:critical-density-limit}, establishes almost-everywhere convergence of $p_V$ to $p_{V_\infty}$ on $\mathbb C$.

\noindent\emph{(iii) Entropy convergence:} To pass from density convergence to differential entropy convergence, we construct an integrable majorant for the entropy integrand using the bounds established in (ii). In particular, the majorant obtained from \eqref{e:critical-exponent-bound}, when substituted into \eqref{e:critical-density-transform}, bounds $p_V$ uniformly on the compact annulus
\begin{equation*}
\mathcal K\triangleq\{z\in\mathbb C:(2\tau)^{-2}\leq|z|\leq4\},
\end{equation*}
thereby ensuring uniform boundedness of $|p_V\ln p_V|$ on $\mathcal K$. Outside $\mathcal K$, where $d(z)$ is bounded away from zero, \eqref{e:critical-density-tail} gives $p_V(z)\leq1$ uniformly for sufficiently large $A$. Consequently,
\begin{align*}
|p_V(z)\ln p_V(z)|
&\!\overset{(a)}{\leq}C_1\sqrt{p_V(z)}\\
&\leq C_2 A e^{-A^2d(z)^2/2}\\
&\!\overset{(b)}{\leq} C_3e^{-d(z)^2/4},
\end{align*}
where (a) follows from $|t\ln t|=O(\sqrt t)$ as $t\to0^+$, while (b) follows from $d(z)$ being bounded away from zero outside $\mathcal K$, with constants $C_1,C_2,C_3>0$ independent of $A$ and $z$. Since $d(z)=|z|-1$ for $|z|>1$, the resulting Gaussian-tail majorant is integrable outside $\mathcal K$. Together with uniform boundedness on $\mathcal K$, this provides an integrable majorant for $|p_V\ln p_V|$ on $\mathbb C$. We therefore have
\begin{align}
\lim_{A\to\infty}\mathcal H(V)
&=-\lim_{A\to\infty}\int_{\mathbb C}p_V(z)\ln p_V(z)\,\dd z\notag\\
&\!\overset{(a)}{=}-\int_{\mathbb C}\lim_{A\to\infty}[p_V(z)\ln p_V(z)]\,\dd z\notag\\
&\!\overset{(b)}{=}-\int_{\mathbb C}p_{V_\infty}(z)\ln p_{V_\infty}(z)\,\dd z\notag\\
&=\mathcal H(V_\infty),
\label{e:critical-entropy-limit}
\end{align}
where (a) follows from dominated convergence, whereas (b) follows from the almost-everywhere density convergence established in (ii) together with continuity of $t\ln t$ on $[0,\infty)$ under the convention $0\ln0=0$. This establishes (a) of \eqref{e:critical-entropy-lower}.

\section{Technical Details for Corollary~\ref{cor:critical}}\label{app:critical-asymptotics}
This appendix establishes the small- and large-$c$ entropy expansions in \eqref{e:small-c-entropy} and \eqref{e:large-c-entropy}, together with the asymptotic integral evaluation used to derive \eqref{e:large-c}.

\subsection{Small-$c$ Asymptotics}

To establish \eqref{e:small-c-entropy}, decompose $W\sim\mathcal N(0,c^2x^6/8)$ as $W=\Theta+2\pi K$, where $\Theta\in[-\pi,\pi)$ is the wrapped phase and $K\in\mathbb Z$ is the winding index. We have
\begin{align*}
e^{\mathcal H_c(x)}
&=e^{\mathcal H(\Theta)}\\
&\overset{(a)}{=}e^{\mathcal H(W)-\mathcal H(K\mid\Theta)}\\
&=\exp\left[\frac12\ln\frac{\pi ec^2x^6}{4}-\mathcal H(K\mid\Theta)\right]\\
&=\frac{c\sqrt{\pi e}}{2}x^3e^{-\mathcal H(K\mid\Theta)}\\
&\overset{(b)}{=}\frac{c\sqrt{\pi e}}{2}x^3[1+o(1)],
\end{align*}
where (a) follows from the entropy chain rule, while (b) follows from $0\leq\mathcal H(K\mid\Theta)\leq\mathcal H(K)\to0$ uniformly over $x\in\mathcal X$. Specifically, the Gaussian tail bound gives
\begin{equation*}
\Pr(|K|\geq m)
\leq2\exp\left[-\frac{4(2m-1)^2\pi^2}{c^2\tau^6}\right],
\qquad m\geq1.
\end{equation*}
Using $-p\ln p\leq2\sqrt p$, we obtain
\begin{align*}
\mathcal H(K)
&=-\sum_{k\in\mathbb Z}\Pr(K=k)\ln\Pr(K=k)\\
&\leq-\Pr(K=0)\ln\Pr(K=0)\\
&\quad+4\sqrt{2}\sum_{m=1}^\infty
\exp\left[-\frac{2(2m-1)^2\pi^2}{c^2\tau^6}\right]\\
&\to0,
\end{align*}
uniformly over $x\in\mathcal X$ as $c\to0^+$, justifying (b).

\subsection{Large-$c$ Asymptotics}

To characterize the entropy deficit in \eqref{e:large-c-entropy}, we use the Fourier expansion of the wrapped Gaussian density obtained from the Gaussian characteristic function:
\begin{align*}
2\pi p_c(\eta\mid x)
&=1+2\sum_{m=1}^\infty e^{-m^2c^2x^6/16}\cos(m\eta)\\
&=1+2e^{-c^2x^6/16}\cos\eta
+O(e^{-c^2x^6/4}),
\end{align*}
uniformly over $x\in\mathcal X$ and $\eta\in[-\pi,\pi)$. Consequently,
\begin{align*}
&\ln(2\pi)-\mathcal H_c(x)\\
&=\int_{-\pi}^{\pi}p_c(\eta\mid x)
\ln[2\pi p_c(\eta\mid x)]\,\dd\eta\\
&\overset{(a)}{=}\frac{1}{4\pi}\int_{-\pi}^{\pi}
[2\pi p_c(\eta\mid x)-1]^2\,\dd\eta
+O(e^{-3c^2x^6/16})\\
&\overset{(b)}{=}\frac{e^{-c^2x^6/8}}{\pi}
\int_{-\pi}^{\pi}\cos^2\eta\,\dd\eta
+O(e^{-3c^2x^6/16})\\
&=e^{-c^2x^6/8}[1+O(e^{-c^2x^6/16})],
\end{align*}
where (a) follows from the Taylor expansion $(1+t)\ln(1+t)=t+t^2/2+O(|t|^3)$ together with the normalization of $p_c$, whereas (b) follows from the preceding Fourier expansion. Both expansions hold uniformly over $x\in\mathcal X$, establishing \eqref{e:large-c-entropy}.

It remains to evaluate the asymptotic integral arising in the derivation of \eqref{e:large-c}. We have
\begin{align*}
&\int_1^\tau x^{-5}e^{-c^2x^6/8}\,\dd x\\
&\overset{(a)}{=}\frac{4e^{-c^2/8}}{3c^2}
\int_0^{c^2(\tau^6-1)/8}
e^{-v}(1+8v/c^2)^{-5/3}\,\dd v\\
&\overset{(b)}{\sim}\frac{4e^{-c^2/8}}{3c^2}
\int_0^\infty e^{-v}\,\dd v\\
&=\frac{4e^{-c^2/8}}{3c^2},
\end{align*}
where (a) follows from the change of variables $v=c^2(x^6-1)/8$, while (b) follows from dominated convergence, since the transformed integrand, extended by zero beyond its integration domain, converges pointwise to $e^{-v}$ and is dominated by the same integrable function.

% \section{Technical Details for Theorem~\ref{thm:binary}}\label{app:binary}
% \input{AppendixC.tex}

\bibliographystyle{IEEEtran}
\bibliography{ref}
\end{document}